\documentclass[sigconf, nonacm]{acmart}

\usepackage{multicol}
\usepackage{graphicx}
\usepackage{longtable}
\usepackage{multirow}
\usepackage{makecell}
\usepackage{enumitem}
\usepackage{subcaption}
\usepackage{ragged2e}
\usepackage{pifont}
\usepackage{amsmath}
\usepackage{array}
\newcolumntype{C}[1]{>{\centering\arraybackslash}m{#1}}

\AtBeginDocument{%
  }

\setcopyright{acmlicensed}
\copyrightyear{2018}
\acmYear{2018}
\acmDOI{XXXXXXX.XXXXXXX}
\acmConference[Conference acronym 'XX]{Make sure to enter the correct
  conference title from your rights confirmation email}{June 03--05,
  2018}{Woodstock, NY}
\acmISBN{978-1-4503-XXXX-X/2018/06}

\begin{document}

\title{Rethinking Conversational Child-Agent Interaction Through the Lens of Conversational Agency}


\author{Xiajie Zhang}
\email{xiajie@mit.edu}
\affiliation{%
  \institution{Massachusetts Institute of Technology}
  \city{Cambridge}
  \country{USA}}

\author{Safinah Ali}
\email{sa9140@nyu.edu}
\affiliation{%
  \institution{New York University}
  \city{New York City}
  \country{USA}}

\author{Dena Phillips Henry}
\email{Dhenry@gsu.edu}
\affiliation{%
  \institution{Georgia State University}
  \city{Atlanta}
  \country{USA}}

\author{Robin Morris}
\email{Dhenry@gsu.edu}
\affiliation{%
  \institution{Georgia State University}
  \city{Atlanta}
  \country{USA}}

\author{Cynthia Breazeal}
\email{cynthiab@media.mit.edu}
\affiliation{%
  \institution{Massachusetts Institute of Technology}
  \city{Cambridge}
  \country{USA}}

\author{Hae Won Park}
\email{haewon@media.mit.edu}
\affiliation{%
  \institution{Massachusetts Institute of Technology}
  \city{Cambridge}
  \country{USA}}


\renewcommand{\shortauthors}{XXX et al.}

\begin{abstract}
Children are increasingly exposed to conversational agents (CAs) in their everyday lives, from smart toys and voice assistants to social robots. These agents are often powered by AI models designed to support general-purpose conversational capabilities, such as responsiveness and rapid turn-taking, without explicit consideration of children's communicative and developmental needs. Although these models may improve the fluency of multi-turn conversations in child-agent interaction (CAI), conversational fluency alone does not guarantee a developmentally supportive conversational experience. Furthermore, evaluations centered on children's individual conversational behaviors (e.g., turn-taking count, accuracy) or the quality of agent-generated responses (e.g., appropriateness) may overlook the interactional dynamics through which such experiences emerge. To address this gap, we draw on Gibson's sociolinguistic theory of \textit{Conversational Agency} to conceptualize children's exercise of agency through the constraints that emerge in CAI. We operationalize this conceptual model through observable conversational behaviors and conduct a comprehensive conversational analysis of a corpus of multi-turn child–robot conversations collected in an in-situ, longitudinal study. Our analysis reveals how agent behaviors may shape children's conversational participation roles, introduce friction in meaningful turn-taking, and render children's conversational contributions vulnerable to insufficient uptake. Drawing on these analytical insights, we propose design guidelines for developing agency-supportive conversational agents. Together, this work contributes a contextualized conceptual and analytical framework for examining children's conversational agency in CAI and advocates for conversational agency as a core design consideration in supporting children's communicative needs.


\end{abstract}




\received{20 February 2007}
\received[revised]{12 March 2009}
\received[accepted]{5 June 2009}

\maketitle

\section{Introduction}
Conversational agents (CAs) have long been envisioned as technologies to support personalized language learning and early development for children \citep{xuSameBenefitsDifferent2021, xu2020exploring, zhang2023social, michaelisReadingSociallyTransforming2018, malnatskyRobotBookwormFostering2026}, predating recent advances in Generative AI (Gen-AI). Prior research has mostly explored the educational implication (e.g., comprehension \cite{xu2022dialogue}) and influence on children's behaviors (e.g., trust \cite{li2024younger}) with simple turn exchange with scripted CA dialogs. Recent advancements in Gen-AI feature fluent, open-ended, multi-turn conversations with end-to-end models (e.g., OpenAI Real-time \cite{openai2026gptrealtime}, Thinking Machines Lab \cite{thinkingmachines2026interactionmodels}), opening up new possibilities for more sophisticated conversational affordance in CAs. Despite these advancements, conversational technologies developed for general purpose have historically struggled to accommodate children's communicative characteristics, as evidenced by persistent performance gaps in automatic speech recognition \citep{ashvin2024evaluation}. The introduction of Gen-AI-powered CAs further raises concerns that extend beyond those associated with conventional CA designs. For instance, safety concerns when children interact with Gen-AI powered CAs (e.g., model hallucination, inappropriate content generation, etc) have raised both academic (e.g., child safety workshop \cite{childsafetyai2026}) and societal attention (e.g., U.N.'s report on AI's harm on children \cite{UNPanelAI2026Children}), especially after incidents being reported with commercially available AI product for children and parents (e.g., BBC on AI toys \cite{bbc_ai_toys_2026}). While policies and guidelines have been proposed as oversights for child-facing AI product in areas such as safety, rights, and developmental appropriateness (e.g., UNICEF policy 2025 \citep{unicef2025guidance}; UNCRC \citep{UNCRC2021}), such effort often focus on safeguarding AI-generated behaviors; beyond that, an important research challenge lies at the interactional level: how might the structure and dynamics of repeated conversational interaction with CAs shape children's communicative behaviors and developing capabilities, and how can CAs be designed to support these capabilities?

Research in child-agent interaction (CAI) have paid substantial attention in studying conversational interactions between children and AI agents over the last decade \cite{garg2022last, rohlfingSocialDialogicalRoles2022}. For instance, early work in CAI found that children's social perception of agents (e.g., identify attribution) and how interaction modalities shape children's perceived intelligence \cite{drugaHeyGoogleIt2017}. A great body of work has focused on children's behaviors when conversing with an agent (e.g., response accuracy cite{xuSameBenefitsDifferent2021}, information-seeking behaviors \cite{oh2025hey}, and trust on informants \cite{baumann2023people}). Some work investigated common breakdowns \cite{beneteauCommunicationBreakdownsFamilies2019, liSaidKnightNot2024, parreiraCallingBackupHow2026} in conversational interaction with special attention to children's repair behaviors \cite{liSaidKnightNot2024, parreiraCallingBackupHow2026}. While these studies provide valuable insights on children's social perception and conversational behaviors with a CA, less is understood about how children's communicative behaviors emerge through the unfolding dynamics of multi-turn child-agent conversations. In particular, while previous work focus on how and whether a conversation with CA might be sustained, whether children can actively shape the conversation received less attention.

Children's ability to shape the conversation is particularly important as they are not merely a recipient of linguistic or instructional input from the conversational partner. Early developmental theories suggest that social speech are critical developmental opportunities where children learn to express intentions, articulate thoughts, and negotiate meanings with others \cite{vygotsky1978}. An important dimension of such developmental opportunities is children's ability to actively contribute to and shape conversations. In \citeauthor{gibsonSeizingMomentProblem2000}'s theory, such ability is conceptualized as \textit{Conversational Agency}, one's capacity to successfully contribute to a conversation while opportunistically advancing it toward one's goals \cite{gibsonSeizingMomentProblem2000}. In his view, people in conversations with others face constraints on \textit{when} they can speak, \textit{to whom} they can speak, \textit{what} they can speak, and \textit{what} they can expect from others and vice versa \citep{gibsonSeizingMomentProblem2000}. Exercising conversational agency, therefore, depends not only on an child's ability to recognize and seize conversational opportunities but also on how their conversational partners accommodate, respond, and cooperatively support to such opportunities.

In this work, we contextualize Gibson's framework in conversational CAI to examine how children exercise conversational agency and how their opportunities to do so may be enabled or constrained by Gen-AI-powered conversational agents. With the ongoing discussions within the broader HCI community on how conversational AI might influence human agency \citep{wuInterfaceRelocatingHuman2026, ayobiConversationalAITaking2026}, analytical and empirical work on how conversational AI support--or constrain--children's agency remains underexplored in the context of CAI \citep{voyseyAgencyChildAI2026}. We therefore make the following contributions:
\begin{itemize}
    \item We contextualize \citeauthor{gibsonSeizingMomentProblem2000}'s theory of \textit{Conversational Agency} for child–agent interaction to conceptualize how conversational constraints—one-speaker, participation-shift, relevance, and ritual constraints—manifest in child-agent conversations and shape children's opportunities to exercise agency. Complementary to broad theories of agency \citep{bandura2006toward, emirbayer1998agency, brodAgencyDoesNot2026}, conversational agency situates agency specifically within the contingencies of conversational interaction, providing an analytical lens for examining how conversational participants create and seize opportunities to contribute.
    \item Methodologically, we operationalize the conceptual model through observable conversational behaviors and metrics that capture different facets of children's conversational participation, complementing conventional measures of conversational performance (e.g., turn-taking ratio \cite{chenSocialRobotsConversational2025}, accuracy \cite{xuSameBenefitsDifferent2021}). We additionally introduce \textit{interaction propensity} as a behavioral measure of children's tendency to voluntarily engage with the CA, providing a complementary perspective on children's preferences for interacting with the technology.
    \item Empirically, we conduct a comprehensive conversational analysis of educational child–robot conversations collected through an in-situ, longitudinal study, examining how children exercise conversational agency during collaborative discourse and communication breakdowns, and how the robot CA's behaviors may enable or constrain such opportunities.
    \item Finally, we synthesize our empirical findings through \citeauthor{brodAgencyDoesNot2026}'s design-oriented model of agency, translating insights regarding conversational constraints into concrete design guidelines for supporting children's exercise of conversational agency.
\end{itemize}
 
\section{Related Work}
\subsection{Conversational Child-Agent Interaction}
Conversational agents (CAs) have been studied as a potential technology to support children's language development by delivering open-ended pedagogical prompts and scaffolding children's answers \citep{xu2020exploring, xuSameBenefitsDifferent2021}. \cite{xuSameBenefitsDifferent2021} shows that children responded to questions posted by a (disembodied) CA with accuracy similar to that when the questions were posted by a human adult, despite the fact that children tend to use simpler language (e.g., lexicon, complexity) when conversing with the agent. These findings suggest CAs might have comparable educational outcomes when scaffolding children's answer in dialogic reading. 
In a parallel track, embodied agents (e.g., social robots) have also been studied to support children's literacy learning in story reading \citep{zhang2023social, malnatskyRobotBookwormFostering2026, michaelisReadingSociallyTransforming2018}, social-emotional learning \citep{wrightFictionalVsFactual2026}, and parent-child co-reading \citep{chenSocialRobotsConversational2025}, focusing on the influence of robot's social behaviors and socially supportive roles in conversational interactions. 

Beyond children's responses to agent-initiated pedagogical prompts, another line of research has examined children as active participants in conversation with CAs \cite{drugaHeyGoogleIt2017, li2024younger, oh2025hey}.
Cognitive science research suggests that such behaviors are children's \textit{intentional} behaviors, from a young age, to learn from others with \textit{motives} that change as they develop \citep{chouinardChildrensQuestionsMechanism, molinaroMultifacetedInformationseekingMotives2023}. Children's social-information seeking behaviors are influenced by a variety of factors, such as the historical accuracy of the informant, their affiliation, and informativeness \citep{harris2011young, gweonSinsOmissionChildren2014, millsLearningWhoKnows2016}. In CAI, children's social-information-seeking behaviors are primarily examined using proxy tasks that explicitly elicit children's questions \citep{oh2025hey, unlutabak2025children}, and empirical findings suggest that depends on the robot informant's historical accuracy and informativeness, children selective put their trust on the robot informant--similar to findings in human-human studies \citep{li2024younger, geng2025living}. In \citeauthor{li2024younger}'s study, they show that such selective trust might be developmentally dependent: 5-year-olds trust an accurate robot informant more than an inaccurate human informant, while younger children are more likely to choose the human informant \citep{li2024younger}. While previous work mostly examine those effect in one-turn question-response, more recent work started exploring similar phenomenon in an unfolding multi-turn conversational interaction. For instance, \citeauthor{oh2025hey}'s study found that children have an acute sense of uncertainty when the chatbot gives false information and alter their follow-up questions to seek reconciliation \citep{oh2025hey}. These findings suggest that children's information-seeking behaviors are not merely isolated acts of question-asking but can unfold and adapt in response to their conversational partner's contributions. Understanding children's pursuit of communicative goals, therefore, requires attention to both their intentions and the interactional conditions under which they can act upon them. However, many of such work focuses on  disembodied CAs, such as commercially available smart speakers (e.g., google home \cite{drugaHeyGoogleIt2017}) or virtual interface (e.g., static avatar \cite{oh2025hey}) and explore designs on the \textit{conversation strategy/flow} (e.g., agent's scaffolding dialog flow). Research in embodied conversational agents  (i.e., virtually embodied or physically embodied) often emphasize the design components of the interactional mechanisms through which conversational exchanges are coordinated, such as nonverbal communication and multi-modal interaction \cite{cassell2000designing}. Social robot represents an example of embodied conversational agents with physical embodiment. Previous work in HRI has explored different design aspects of communicative interaction, such as turn-taking mechanics \cite{skantzeApplyingGeneralTurntaking2025}, mixed-initiative interaction (e.g., \cite{thomazTurnTakingBased2011}), and non-verbal communication (e.g., \cite{mutluNonverbalLeakageRobots2009}). These dimensions of conversational design are consequential not only for interactional fluency but also for determining when and how conversational participants can contribute, initiate exchanges, and influence the direction of an interaction.

With advances in Gen-AI, recent studies in social robotics \cite{malnatskyRobotBookwormFostering2026} and CAI  \cite{oh2025hey} have begun to explore more open-ended, multi-turn conversational interactions using these models as the speech and language backbone. While these models enable more flexible conversational exchanges, some interaction decisions that were previously implemented through explicit design may now be embedded in learned model behaviors or governed by tunable parameters within the broader conversational system (e.g., the agent's eagerness to respond or voice activity thresholds for detecting turn transitions). These design decisions remain consequential for children's conversational experiences, particularly their ability to pursue their communicative intentions throughout an unfolding conversation. While previous studies have provided valuable insights into how CAs can scaffold children's learning, the emergence of Gen-AI-powered CAs calls for greater attention to how conversational interaction design shapes children's active participation. Complementing recent efforts to establish design guidelines for children's safety \citep{kurianDesigningChildSafeConversational2025}, age-appropriateness \citep{wangInformingAgeAppropriateAI2022}, and developmental alignment \citep{kurianDevelopmentallyAlignedAI2025, rudenkoChildFactorChild2024}, our work focuses on understanding how CA design may enable or constrain children's exercise of conversational agency.

\subsection{Children's Agency in the Era of Conversational AI}
Agency is regarded as a foundational concept in HCI and often used to inform or justify design choices. However, its definition across HCI literature often encompasses a variety of interpretations (e.g., material independence, sense of control) \citep{bennettHowDoesHCI2023}. This conceptual ambiguity also pertains to CAI literature. The results of a recent review by \citeauthor{voyseyAgencyChildAI2026} suggest that few studies employed a formal definition of agency when designing to support children's agency, making it challenging to synthesize which designs are effective in different contexts \citep{voyseyAgencyChildAI2026}. Also, previous work often focuses on a general form of agency \citep{hubbard2021voice} or on agency as material control  (e.g., data agency \citep{babai2025navigating, toivonen2022interacting}), without a situated understanding of agency within interaction contexts. Additionally, common approaches to supporting agency is often providing control \citep{hubbard2021voice} or offering choices \citep{atabey2025fairness}. Although valuable, these approaches alone may not account for individuals' varying capabilities to exercise agency within particular interactional contexts. As a response to this simplification in design, \citeauthor{brodAgencyDoesNot2026} propose a three-step model when considering supporting agency: (a). one's \textbf{opportunity} to make decisions, (b). one's \textbf{capacity} to make decisions, and (c). one's \textbf{capacity to enact} decisions \citep{brodAgencyDoesNot2026}. The three-step model is particularly relevant when the person in the situation is not assumed to \textit{automatically possess the ability to make and exercise related decisions} (e.g., self-regulated learning) \citep{brodAgencyDoesNot2026}. Based on this perspective, the model is well-suited in CAI contexts, as children's knowledge and capability of navigating the interaction with AI agents differ greatly across individuals and developmental stages. While this model highlights important conditions for supporting children's agency, understanding how these conditions manifest in conversational interaction requires a more situated conceptualization of agency. Moreover, general design principles, such as providing a sense of control or offering choices, offer limited guidance on how agency manifests and can be supported within the moment-to-moment dynamics of conversational interaction. As conversational AI becomes ubiquitous, it is important to understand in what CA design might hinder or promote children's agency during conversational interactions.

More broadly, human agency in the context of conversational AI has sparked some recent discussions \citep{ayobiConversationalAITaking2026, wuInterfaceRelocatingHuman2026}. 
\citeauthor{ayobiConversationalAITaking2026} argue that agentic conversational agents might displace one's \textbf{personal agency} by hindering one's ability to participate, act, reflect, and regulate; further, it might also undermine one's \textbf{social agency} through amplified power asymmetries and enforcing misrepresented social identity \citep{ayobiConversationalAITaking2026}. 
In a different view, \citeauthor{wuInterfaceRelocatingHuman2026} focus on one's \textbf{agency} in \textbf{micro-interactions} and argue that instead of being eroded, human agency is \textit{relocated} to the communicative interaction and evaluative process in the age of conversational AI \citep{wuInterfaceRelocatingHuman2026}. From this perspective, \citeauthor{wuInterfaceRelocatingHuman2026} advocate for reframing \textit{agency} beyond \textit{control over interfaces} and focusing on how to design systems that better afford communicative functions that support the intended outcomes (e.g., negotiation, revision) \citep{wuInterfaceRelocatingHuman2026}. Although differing in their interpretations of AI's influence on human agency, both perspectives underscore the importance of examining agency within communicative interactions rather than solely through conventional notions of control.

In the context of CAI, children's exercise of agency may be particularly sensitive to the design of CAs, given their developing linguistic and conversational capabilities. To establish a more situated conceptualization of agency in conversational CAI, we draw on \citeauthor{gibsonSeizingMomentProblem2000}'s theory of \textit{Conversational Agency} as a conceptual framework for analyzing children's conversational behaviors, examining an existing CA design with a real-world study, and informing future design considerations. While other theoretical accounts of agency exist, including \citeauthor{bandura2006toward}'s psychological account \citep{bandura2006toward} and \citeauthor{emirbayer1998agency}'s temporal account \citep{emirbayer1998agency}, Gibson's theory situates agency specifically within the contingencies and constraints of conversational interaction. Such a contextualized framework enables a more fine-grained examination of how agency is exercised under different interactional scenarios. Furthermore, it can be complemented by design-forward frameworks, such as Brod's model \cite{brodAgencyDoesNot2026}, when translating interactional insights into agency-supportive design considerations. In the following section, we provide an overview of Gibson's theory of conversational agency.

\subsection{Gibson's Conversational Agency Theory}
\citeauthor{gibsonSeizingMomentProblem2000} conceptualizes \textit{Conversational Agency} as one's ability to participate in a conversation and advance it towards their intended goal. He distinguishes \textit{technical agency}, one's ability to participate in the conversation and turn taking, from their \textit{colloquial agency}, which is the higher-level ability to advance one's personal objectives, steer the topic, or achieve communicative goals 
through exercising their \textit{technical agency} \citep{gibsonSeizingMomentProblem2000}. In his view, a person in conversation continuously faces conversational constraints that might limit \textit{when} they can speak, \textit{to whom} they can speak, \textit{what} they can speak, and \textit{what they can expect} from others by the rule of cooperation. Those implicit constraints, embedded in the social contexts of the conversation (e.g., conversational partner, situation, culture), might hinder a person's \textit{technical agency} to contribute to the conversation. The hindrance of \textit{technical agency}, in turn, compromises the person's \textit{colloquial agency} to achieve what they intended to do. He further argues that conversational agency becomes possible when these constraints are \textit{loosened} at opportune moments. Although conversational agency was developed to characterize human-human communication, it offers a useful lens for examining human-agent interaction: the design of a CA can similarly impose, maintain, or relax constraints on how a person participates in conversation. When an agent rigidly enforces such constraints, it may limit not only a person's immediate opportunities to contribute, but also their ability to steer the interaction toward their own communicative goals. This dynamic is already visible in empirical studies of CAI. For instance, in \citeauthor{han2025empowering}'s study of collaborative story creation with a chatbot, children reported restricted control over story development when the chatbot persistently steered the interaction toward a particular storyline \citep{han2025empowering}. Such findings suggest that supporting children's agency requires considering not only what conversational capabilities an agent provides, but also how its design structures children's opportunities to exercise those capabilities. When an agent rigidly enforces constraints, it may limit not only a person's immediate opportunities to contribute, but also their ability to steer the interaction toward their own communicative goals.

Prior work has applied \citeauthor{gibsonSeizingMomentProblem2000}'s theory to examine how communicative technologies shape conversational agency. \citeauthor{silvaIncreasingPerceivedAgency2019}, for example, examined how enabling users to interrupt a voice agent can support perceived conversational agency in a driving context \citep{silvaIncreasingPerceivedAgency2019}. \citeauthor{valenciaConversationalAgencyAugmentative2020} extended Gibson's conversational constraints to examine the experiences of augmented communicators (ACs) using augmentative and alternative communication (AAC), identifying device, task, and relationship constraints that shape opportunities to exercise agency \citep{valenciaConversationalAgencyAugmentative2020}. Together, these works demonstrate how conversational agency can reveal ways that technological and interactional designs afford or constrain people's participation. Building on this approach, we contextualize Gibson's four conversational constraints in CAI to examine how CA design may shape children's opportunities to exercise conversational agency.

\noindent\textbf{One-Speaker Constraint} Although brief overlaps occur in human conversation, the conversational floor is generally occupied by one speaker at a time, requiring others to wait for or seize opportunities to speak \citep{gibsonSeizingMomentProblem2000}. In CAI, turn-taking design similarly structures \textit{when} a child can take the floor and, consequently, their \textit{technical agency} to contribute. Traditional CAs with rigid turn-taking may require the child to wait until the agent relinquishes the floor, reducing opportunities for timely or spontaneous contributions while minimizing turn-transition hazards. Commercial voice agents have introduced mechanisms such as keyword activation to yield the floor, while recent Gen-AI conversational models use voice activity to support more flexible floor-taking. Prior work similarly shows that affording ``barge-in'' in voice agent can increase users' perceived conversational agency \citep{silvaIncreasingPerceivedAgency2019}. The one-speaker constraint may be less consequential when children only need to respond to agent-initiated prompts, but becomes particularly important when they seek to initiate, elaborate, or redirect the conversation on their own terms.

\noindent\textbf{Participation-Shift Constraint} A participation-shift (P-S) occurs when the speaker and addressee change across turns, constraining \textit{who} is expected or afforded an opportunity to speak next \citep{gibsonSeizingMomentProblem2000}. In group conversations, this constraint is particularly salient when a speaker addresses a specific person, affording that person the next turn while temporarily constraining others who may wish to contribute. In group CAI, an agent's decisions about whom to address can therefore shape each individual child's \textit{technical agency}. Prior work has designed AI facilitators to promote balanced group participation \citep{gillet2021robot}; however, balanced participation does not necessarily imply individual conversational agency. A child may receive an equal number of turns overall yet be unable to contribute at the particular moments when they have something to say. In dyadic CAI, participation-shift creates a different constraint. Because the child is the only possible addressee following the agent's turn, the shift inherently places an expectation on the child to respond. This expectation may constrain the child's agency when they do not want to respond, do not know how to respond, or would prefer to redirect or disengage from the current exchange. Thus, participation-shift concerns not only whether a person is \textit{afforded} an opportunity to speak, but also whether they have agency over \textit{taking up} an allocated turn. Supporting technical agency therefore requires flexibility on both sides of participation-shift: allowing participants to seize opportunities to contribute when a turn is directed elsewhere, and to decline, defer, or redirect a turn when it is directed to them.

\noindent\textbf{Relevance Constraint} Conversation generally carries an expectation that each contribution is relevant to the preceding turns \citep{gibsonSeizingMomentProblem2000}. This expectation can constrain conversational agency in two ways. First, relevance is often time-sensitive: combined with the one-speaker constraint, a child may have only a limited window to respond before the conversation develops and their intended contribution becomes obsolete or irrelevant. In CAI, an agent that rapidly advances the conversation--for example, by making multiple comments or asking successive questions without yielding the floor--may therefore constrain a child's \textit{technical agency} by eliminating opportunities to make relevant contributions. Second, relevance can constrain attempts to redirect the conversation. A child may seek to introduce a new topic or pursue an unexpected conversational development, but an agent designed to rigidly maintain a predefined topic or interaction paradigm may neglect, reject, or redirect such attempts. In this case, enforcing relevance can constrain not only the child's \textit{technical agency} to contribute, but also their \textit{colloquial agency} to steer the conversation toward their own interests or communicative goals.

\noindent\textbf{Ritual Constraint} Conversational participants generally follow social and cultural conventions that maintain their own social standing while supporting that of others \citep{gibsonSeizingMomentProblem2000}. Such \textit{ritual constraints} can both support and constrain conversational agency. On the one hand, conversational partners support one another's participation by appropriately taking up communicative acts and protecting each other from interactional vulnerabilities. In CAI, an agent can similarly support a child's agency by cooperatively responding to their communicative acts (e.g., questions, greetings, commands) and supporting repair attempts when communication breaks down, particularly as children are still developing their communicative abilities. Failure to provide such uptake may undermine the child's standing as a competent conversational participant. On the other hand, ritual constraints may limit agency when social expectations or perceived power differences compel a child to respond or comply. Prior work suggests that children place greater trust in and more readily cede control to robots perceived as epistemically competent \citep{brink2020robot, pu2026s}, and may exhibit normative conformity to groups of robots \citep{vollmerChildrenConformAdults2018}. In CAI, an agent positioned as knowledgeable or authoritative may therefore implicitly constrain a child's ability to disagree, challenge, inquire, decline to respond, or otherwise resist the interaction's expected social order. Supporting children's conversational agency thus requires not only preserving their standing through cooperative uptake, but also preserving their agency to \textit{not} comply with the social expectations established by the agent.

Building on Gibson's framework, we examine how conversational design choices, particularly an agent’s conversational strategies and turn-taking mechanics, might influence children's agency through a qualitative case study with real-world conversational data. In the next section, we first describe a longitudinal, observational study of educational child–agent interaction and the conversational agent's design, then discuss how we operationalize conversational agency in the methodology.

\section{Studying Children's Conversational Agency with Generative Conversational Robots}
To demonstrate how the conceptual model of \textit{Conversational Agency} can be operationalized to examine child–robot conversational interaction and inform robot CA design, we present an analytical case study of children's interactions with a Gen-AI-powered educational robot. Our analysis draws on data collected through an in-situ observational study in which children engaged in multi-turn conversations about storybook-related prompts with a social robot powered by OpenAI's real-time conversational model. We first describe the technical implementation and interaction design of the robot in Section~\ref{sec:robot_convo_design}, followed by the observational study protocol in Section~\ref{sec:studies}.

Using Gibson's framework, we understand children's technical and colloquial agency in parallel. Children's technical agency is understood by their  conversational contribution, such as turn-taking ratio, types of participation, the quality of their responses, and initiative-driven communicative behaviors (e.g., questions, requests). Their colloquial agency is understood through the resolution of their initiative-driven communicative behaviors in consecutive conversational turns. Additionally, the underperformance of speech technologies in recognizing children's spoken language has been a well-documented problem \citep{ashvin2024evaluation, shankar2024jibo}, and previous CAI research has paid special attention to children's behaviors in communication breakdowns with a CA \citep{beneteauCommunicationBreakdownsFamilies2019, liSaidKnightNot2024}. While previous work focused on CA's ontological influence on children's repair \citep{liSaidKnightNot2024}, we consider communication breakdown as a special case in which children's technical agency can be understood through their ability to employ repair strategies. Accordingly, their colloquial agency is understood by whether the original breakdown is repaired with the agent's cooperation in a following turn. It is worth-noting that we did not intentionally trigger communication breakdowns in these studies; rather, we sought to observe children's natural recovery responses to breakdowns induced by realistic errors with the current technology, to keep the study results ecologically valid. Additionally, we analyze children's propensity to initiate dialogic interactions with the conversational robot as it can be viewed as children's exercise of their agency to enter an interaction with the robot. Specifically, we ask the following questions in this case study: 
\begin{enumerate}[label=RQ\arabic*.]
    \item How might the robot's conversational design hinder/support children's technical and colloquial agency during regular conversational participation?
    \item How might the robot's conversational design hinder/support children's technical and colloquial agency after a communication breakdown occurs?
    \item How might the robot's conversational design influence children's propensity to interact with it?
\end{enumerate}

\subsection{Conversational Interaction Design}
\label{sec:robot_convo_design}
For the observational study, we developed a fully autonomous system to support dialogic reading between a child and a conversational robot. The system design involves two main components: (a). an interactive storybook app that hosts digitial storybooks and affords exploratory opportunities for literacy learning (e.g., vocabulary learning) and open-ended prompts for dialogic reading; and (b). the robot's conversational design, including its turn-taking mechanics, conversational strategies, and non-verbal behaviors during conversational exchange. 

\subsubsection{Robotic Platform and Interactive Storybook App} 
\begin{figure}[h]
   \begin{minipage}{0.55\linewidth}
    \centering
    \includegraphics[width=1.0\linewidth]{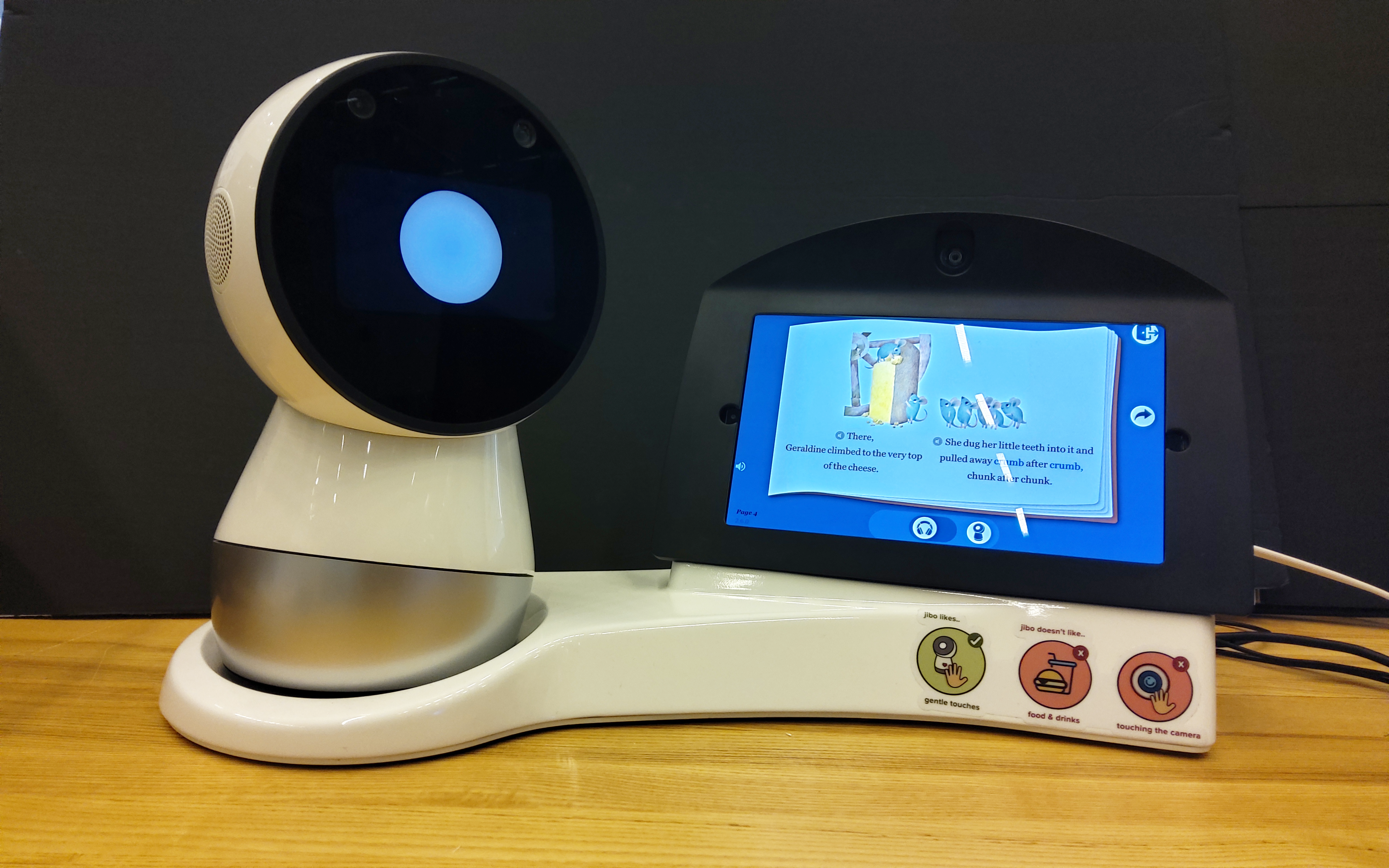}
    \subcaption{Outlook of the Robotic System with Interactive Storybook App.}
    \label{fig:system_overview}
   \end{minipage}
   \hfill
   \begin{minipage}{0.48\linewidth}
     \centering
     \includegraphics[width=1.0\linewidth]{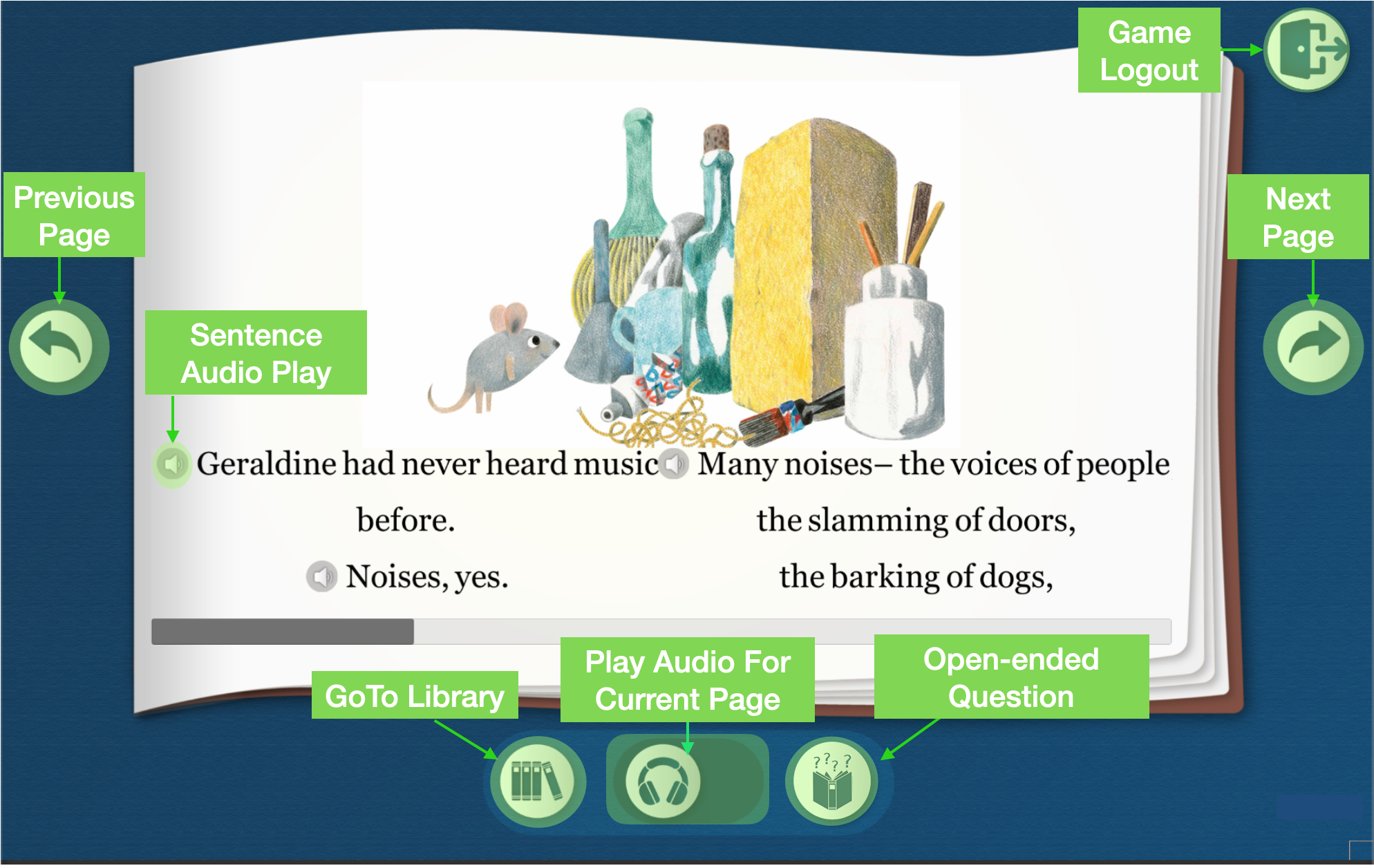}
     \subcaption[]{Interactive Components of the Storybook Interface.}
     \label{fig:functionalities}
   \end{minipage}
    \begin{minipage}{0.48\linewidth}
     \centering
     \includegraphics[width=1.0\linewidth]{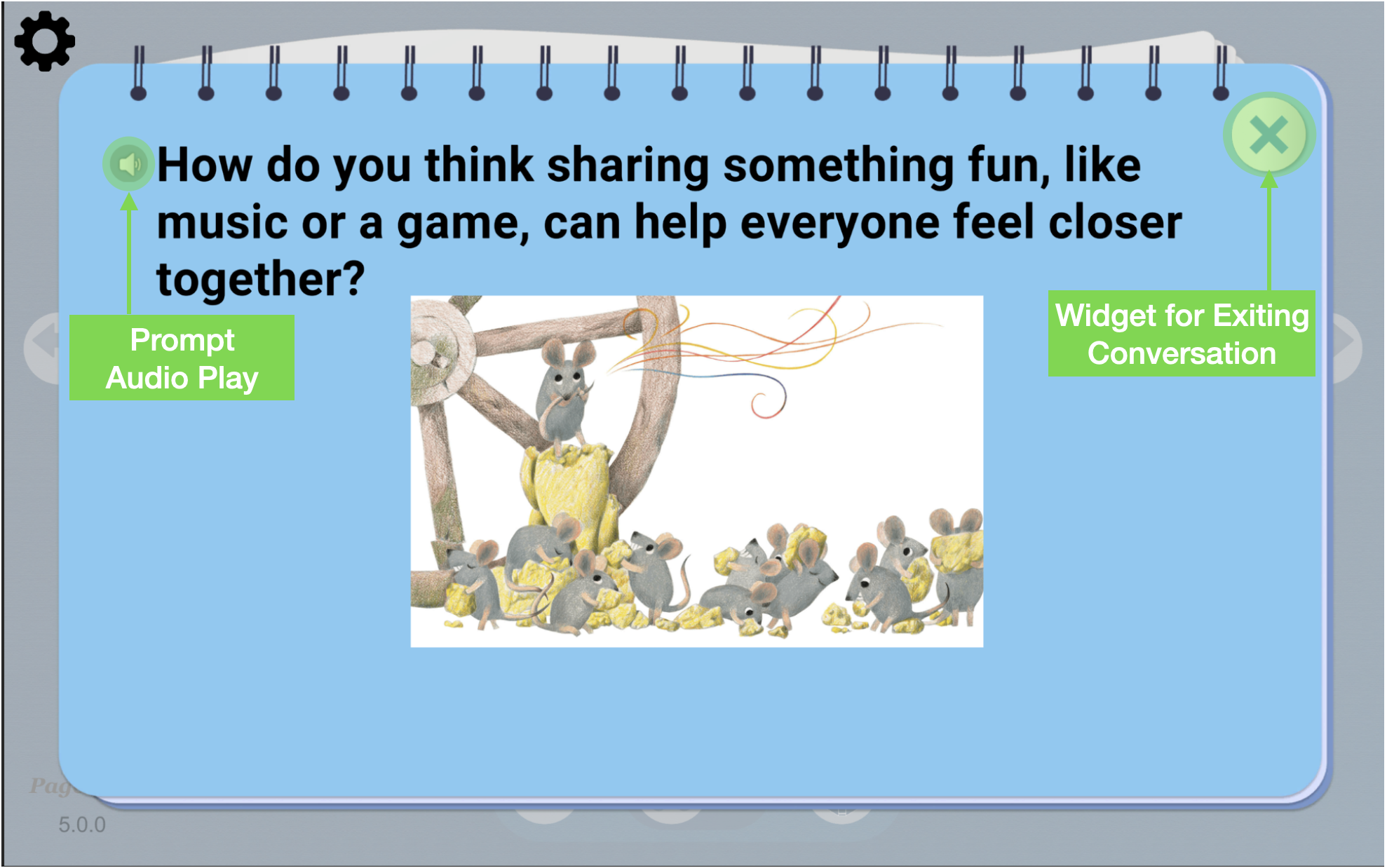}
     \subcaption[]{The Prompt Panel in Storybook.}
     \label{fig:question_page}
   \end{minipage}
    \caption{System overview:  (a) interactive storybook platform with social robot, Jibo, (b) all the functionalities in the digital storybook to support children's reading, such as audio playback and a question button, and (c) the prompt panel when the question button is tapped. Children can listen to the prompt read aloud in a human-like voice via synthetic speech on the tablet, and engage in discussion with the robot CA. The exit button not only returns to the storybook, but also triggers the CA to end the conversational interaction. }
    \label{fig:storybook_system}
\end{figure}

The robotic platform used in our system is Jibo \citep{Jibo2017}, a tabletop conversational robot with a robotic, peer-like voice that can display non-verbal cues (e.g., eye movements, emojis, subtle body shifts). The reason for selecting Jibo is because its animated, non-humanoid embodiment offers an non-intimidating design for children, additionally, it is a research platform \citep{park2024jibo} that offers stability in long-term deployment for Human-Robot Interaction research and has been demonstrated in prior child-robot studies \citep{zhang2023social, chenSocialRobotsConversational2025, aliInclusiveCoCreativeChildRobot2025, ramnauthGazeBehaviorLongTerm2025, shankar2024jibo, scassellati2018improving}. Fig.~\ref{fig:system_overview} shows a picture of the system with the social robot, Jibo. 

As mentioned before, we focus on children's dialogic reading, as this is a primary educational application in previous CA research \citep{xu2020exploring, xu2022dialogue, he2025storypal}. The design of the storybook app and prompts for dialogic reading is a non-trivial component of the interaction. For the study, we design an interactive storybook app where children can freely select from a digital library of storybooks and read at their own pace. The app supports in-app text reading narrated by voice actors, as well as exploratory features for children's word learning and pronunciation. The functionalities available on each story page is shown in Fig~\ref{fig:functionalities}. Another main function of the storybook app is to host dialogic reading prompts \footnote{The prompts used on each story page are designed based on seminar work in educational literature (i.e., the CROWD prompts \citep{whitehurst1988accelerating}) and focused on three types of questions (i.e., open-ended, wh-, and distancing questions) to elicit conversational exchange.} from which the child and robot CA can start a discussion. Fig~\ref{fig:question_page} displays the prompt panel where the text is displayed; as the panel opens up, the prompt is automatically narrated by a text-to-speech engine (female, adult-like) to the child. The design choice to use the tablet to narrate the prompt with a different synthesized voice is to separate dialogic prompting from the robot's role so that it maintains a peer-like stance to discuss with the child. A prompt is automatically triggered as the story progresses with a \textit{checkpoint question}, which are higher-level questions based on the story's progression and encourage reflection on the story's overall themes/moral. Based on the storybook length, there might be 3--5 checkpoint questions throughout the book. In addition to automatically-triggered prompts, children can initiate a conversational interaction via the \textit{question button} on each page (see Fig.~\ref{fig:functionalities}). As children are given the option to have more or less interactions with the robot, this allows us to study children's preferences for engagement with the robot CA. In the next paragraphs, we detail the design objective and specifications of the robot CA for dialogic reading in the study. 

\subsubsection{Robot's Dialogic Interaction Design} The design objective for the robot CA's role is a \textit{non-intrusive} dialogic reading partner that \textit{scaffolds} children's answers and shares different perspectives given a dialogic prompt. Thus, the robot interaction (i.e., conversational turn-taking) is only activated when an open-ended question is triggered (either automatic or child-initiated), while the robot maintains a low profile when the child is focused on the story reading. 

After a prompt is triggered and the question is narrated, the robot CA will first wait for the child to give their response. If the child was reluctant to provide a response, the robot CA will probe the child's answer by showing curiosity and encouragement. The \textit{conversational strategy} employed by the robot CAs are informed by educational literature (e.g., PEER \citep{whitehurst1988accelerating}) and focus on facilitating children's understanding of questions and scaffolding their responses through follow-up prompts and hints. This reflects common practices when designing conversational agents to support literacy learning \citep{zhang2023social, he2025storypal, xu2022dialogue}. Additionally, after the child has shared their responses, the robot might build on the child's answer or share an alternative perspective to the question. This is to encourage collaborative discourse between two conversational partners, which emphasizes on building off each other's perspectives for more in-depth discussion, rather than getting one correct answer. We intentionally designed the robot's verbal behaviors to avoid being evaluative of children's responses; rather, to encourage their verbal participation. 

As robot's non-verbal coordination was shown critical to children's engagement and learning in prior work \cite{kennedyHigherNonverbalImmediacy2015, harris2011young}, we implemented rule-based non-verbal behaviors for essential communications in conversational interaction. Specifically, we leveraged the robot platform's innate API to enable minimal non-verbal cues, with rule-based embodied expressions to convey attentiveness in conversational exchange, such as LED light to indicate listening status and turning the robot's body towards the child. This keep the robot's non-verbal design consistent and reasonable for sustaining interaction engagement, a critical component of conversational design in longitudinal interaction (e.g., over a month) as suggested by prior research \citep{tanaka2012children, leyzberg2012physical}, while keeping our analysis foci on the robot's conversational strategy and turn-taking mechanics. 

\subsubsection{Robot's Turn-Taking Mechanics Design} 
\label{sec:convo_strategy_turn_taking}
As recent advancement in AI models have enabled smooth, end-to-end conversational interaction, we apply those models to design the robot's \textit{conversational turn-taking mechanics}. Specifically, we designed a system that enables the robot's contingent turn-yielding and turn-taking leveraging the conversational model's API with the robot's native behaviors. For \textit{turn-exchange indicators}, we leverage the LED light on the robot's torso and the robot's eye motion to signal active listening (i.e., blue light) and speaking (i.e., lights off). During a conversational exchange, the robot always give the floor to the child first by indicating listening, to give the child opportunity to share their responses to the prompt. On the technical implementation, we leveraged OpenAI's end-to-end speech model, \texttt{gpt-realtime}\footnote{https://openai.com/index/introducing-the-realtime-api/},
and its native voice-activity detection (VAD) to detect children's speech at any given time, with dynamical thresholding to adjust the sensitivity based on the turn-taking context. The VAD is used to determine the timing of children's end-of-speech (EoS) with $500$ ms silence detection to enable fast turn-taking exchange with low latency. Upon the EoS detection, the robot turns off its listening indicator, and voice out an utterance generated based on the conversational strategy described above. To enable the robot's dynamic turn yielding, we leverage VAD with slightly higher threshold as indicator for the child's intention to interrupt. Through empirical testing at our enviornment, we set the VAD's threshold at 0.7 when the robot is not speaking (normal), while raising it to 0.9 when the robot is taking a turn speaking so that the child needs to be louder to interrupt the robot's turn. When an interruption intent is detected, the robot stopped its speech immediately, and give the floor back to the child by turning on its listening indicator. With this design, a child can freely interject into the robot's turn if they wish to contribute to the conversation, which enables a more flexible turn-taking for the child. Lastly, for the handling of conversational ending, we used a separate real-time LLM agent to continuously detect conversational ending signals (i.e., from speaker intent and conversational history). Once a conversation ending is detected, the robot conveys a ending statement to stir back to the storybook reading(e.g., ``Let's go back to the story and see what happens next!''), and the app automatically closes the question prompt panel and returns to the storybook. To prevent the dialog goes too long without explicit intent for ending, we provide an ``exit'' button (see Fig.~\ref{fig:question_page}) for the child to preemptively terminate the conversation if they wish to, which will direct them back to the storybook. 

While prior conversational child-robot interaction is often explored with strict turn-taking with simple conversational turns, we are the first few to explore multi-turn, contingent conversational interaction in CRI. Our design combines well-studied conversational strategies from previous single-turn HRI studies with advanced technological affordances in turn-taking, serving as an anchor for holistically understanding the robot's conversational design in the real world. This study presents an timely investigation and opportunity to  consider CA design in the Gen-AI era and its impact on children's behaviors that cannot be captured by measurements used in previous studies (e.g., response accuracy). 

\subsection{In-Situ Study Setup}
\label{sec:studies}
\subsubsection{In-Situ Observational Study Setup} We conduct a longitudinal study in a kindergarten school, where we setup the system in a room that do not interfere with the school's regular activities and programs. To ensure children's safety when using with our system, we require one experimenter with child education experience to closely monitor the interaction. The study protocol is approved by the Institutional Review Board (IRB). The on-site experimenter was approved by the school in accordance with the criteria for conducting on-site studies. The participants were recruited through school emails, and parental consent was obtained through digital signature via DocuSign; additionally, children's verbal assent was obtained before they interacted with the robot CA. Once the child consented, the first session is an introduction session, where the experimenter introduces the robot Jibo to the child and demonstrate how to use the system to read, including how to converse with Jibo (e.g., listening status). Then, the experimenter observes the child to interact with the robot for the remainder of the session to ensure they are familiar with the functionalities. The introduction session is not included in the official sessions, to remove the novelty effect during first exposure. After the introduction session, the child participated in official study session on a weekly or bi-weekly basis. The slight frequency variance is because on-site experimenter has to navigate constraints when running studies in the real-world and children's natural learning environments (e.g., work with the school teacher to find an appropriate time for each child to avoid disrupting their schoolwork). 

\begin{figure}[h]
   \begin{minipage}{0.45\linewidth}
     \centering
     \includegraphics[width=1.0\linewidth]{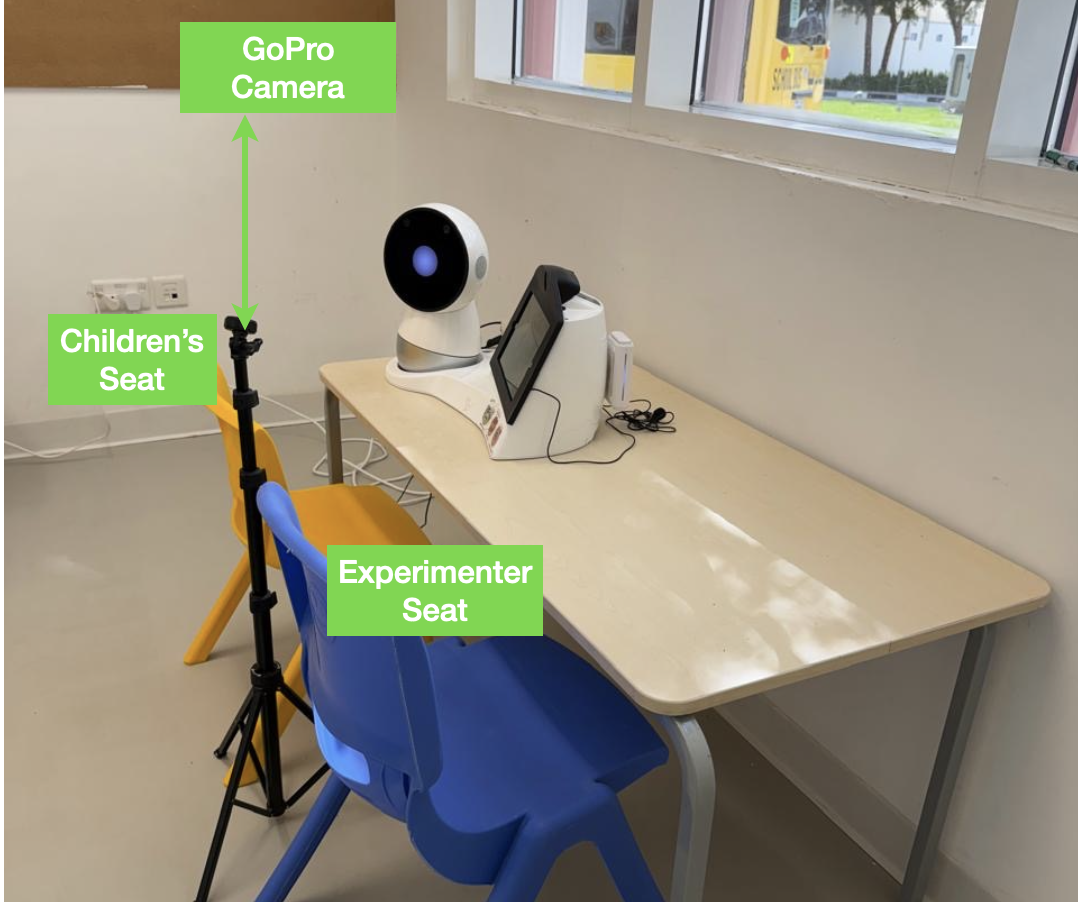}
     \subcaption[]{The station setup in the school site.}
   \end{minipage} \hfill
    \begin{minipage}{0.5\linewidth}
     \centering
     \includegraphics[width=1.0\linewidth]{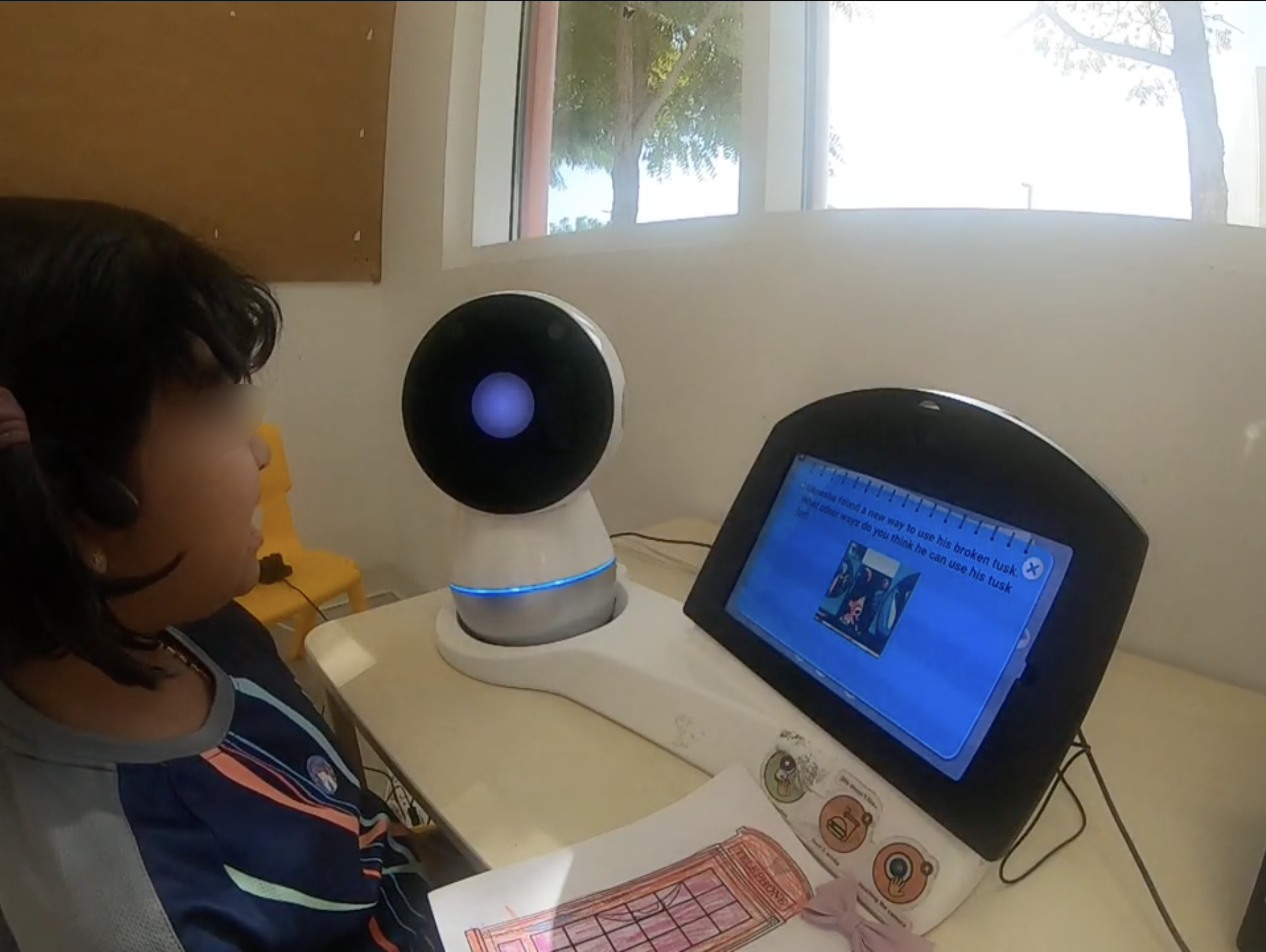}
     \subcaption[]{A child responding to the CA in a discussion.}
   \end{minipage}
    \caption{We conducted the longitudinal study at a school site. (a) shows the setup: children sit on the left yellow chair, while our on-site experimenter sits on the blue chair. The experimenter mainly monitors the interaction with minimal supervision (e.g., system issues). (b) shows the data collection view from the GoPro camera when a child is conversing with the CA. }
    \label{fig:study_setup}
\end{figure}

The school employs a quarter-semester schedule, and our study was planned as a two-semester observational study (from Fall 2025 to Spring 2026), with a winter break in between. However, the study was abruptly halted in Feb 2026 due to escalating geopolitical circumstances. By that time, 19 participants were recruited, with 2 was excluded for not able to complete the introduction session. On average, each participant had 4.13 sessions (excluding introduction). The participant demographics are summarized in Table~\ref{tab:chri-di_demographics}. As observational studies of in-situ child-robot interaction remain scarce, the observational study contribute a unique in-the-wild, multi-turn child-robot dialogic interaction dataset containing rich, naturalistic observations of children's behavior with a conversational robot, despite its early stop. 

{\sffamily
    \begin{table*}[ht!]
        \rmfamily
        \centering
        \begin{tabular}
        {
            C{1.3cm} |
            C{1.3cm}
            C{1cm}
            C{1.2cm}
            C{1.4cm} |
            C{1.3cm}
            C{1.3cm}
            C{1.6cm}
            C{1.6cm}
        }
            {\textbf{PID}}  & 
            {\textbf{Age}} & 
            {\textbf{Gender}} & 
            {\textbf{Sess Cnt}} & 
            {\textbf{Dial Cnt}} &
            {\textbf{TPD-Child}} & 
            {\textbf{TPD-Robot}} & 
            {\textbf{WPT-Child}} 
            & {\textbf{WPT-Robot}} \\
            \Xhline{2\arrayrulewidth}
            P01 & $5.5$ & $F$ & $4$ & $8$ & $3.38 \pm 1.41$ & $5.38 \pm 3.96$ 
            & $2.04 \pm 1.53$ & $14.42 \pm 10.17$\\
            P02 & $5.5$ & $M$ & $4$ & $10$ & $3.00 \pm 2.91$ & $3.10 \pm 3.18$
            & $7.85 \pm 6.95$ & $13.61 \pm 9.28$\\
            P03 & $6$ & $F$ & $4$ & $24$ & $4.58 \pm 2.32$ & $5.46 \pm 3.12$
            & $4.07 \pm 3.26$ & $11.39 \pm 8.31$\\
            P04 & $5.5$ & $M$ & $3$ & $9$ & $3.33 \pm 1.22$ & $3.89 \pm 1.36$
            & $5.34 \pm 5.18$ & $19.06 \pm 10.75$\\
            P05 & $6$ & $M$ & $4$ & $18$ & $5.17 \pm 1.89$ & $5.50 \pm 3.19$
            & $6.91 \pm 6.97$ & $19.80 \pm 11.40$\\
            P06 & $5$ & $F$ & $4$ & $15$ & $3.60 \pm 1.40$ & $4.00 \pm 2.14$
            & $5.76 \pm 5.29$ & $19.96 \pm 11.42$\\
            P07 & $6$ & $F$ & $4$ & $9$ & $2.22 \pm 2.05$ & $2.00 \pm 2.24$
            & $6.59 \pm 4.05$ & $15.75 \pm 13.84$\\
            P08 & $6$ & $M$ & $5$ & $16$ & $1.75 \pm 1.53$ & $1.25 \pm 1.73$
            & $5.96 \pm 4.20$ & $12.32 \pm 12.00$\\
            P09 & $5$ & $M$ & $4$ & $9$ & $5.11 \pm 2.32$ & $5.56 \pm 2.70$
            & $6.27 \pm 6.26$ & $18.41 \pm 9.30$\\
            P10 & $6$ & $F$ & $4$ & $5$ & $3.40 \pm 0.55$ & $3.80 \pm 1.30$
            & $2.64 \pm 1.50$ & $17.63 \pm 9.90$\\
            P11 & $6$ & $M$ & $4$ & $13$ & $5.46 \pm 1.66$ & $5.92 \pm 2.40$
            & $10.68 \pm 11.98$ & $20.51 \pm 13.02$\\
            P12 & $5$ & $M$ & $5$ & $14$ & $4.93 \pm 1.69$ & $4.93 \pm 1.98$
            & $6.49 \pm 5.46$ & $21.25 \pm 12.09$\\
            P13 & $6$ & $F$ & $4$ & $2$ & $4.00 \pm 1.41$ & $4.00 \pm 1.41$
            & $1.63 \pm 1.19$ & $13.38 \pm 9.86$\\
            P14 & $5$ & $M$ & $4$ & $5$ & $1.20 \pm 0.45$ & $1.20 \pm 0.45$
            & $5.50 \pm 2.81$ & $23.50 \pm 10.50$\\
            P15 & $5.5$ & $F$ & $5$ & $14$ & $4.86 \pm 2.03$ & $4.50 \pm 1.95$
            & $6.90 \pm 6.56$ & $13.46 \pm 8.83$\\
            P16 & $6$ & $M$ & $4$ & $14$ & $5.29 \pm 3.52$ & $5.07 \pm 3.27$
            & $5.96 \pm 6.07$ & $19.68 \pm 11.17$\\
            \Xhline{2\arrayrulewidth}
            Aggregated (Avg.) & $5.63 \pm 0.43$ & $7:9$ (F/M) & $4.13 \pm 0.5$ & $11.56 \pm 5.54$ & $4.06 \pm 2.33$ & $4.32 \pm 2.88$
            & $6.17 \pm 6.59$ & $17.05 \pm 11.19$ \\
            \Xhline{2\arrayrulewidth}
        \end{tabular}
        \captionsetup{width=\linewidth}
        \caption{Participant demographics and descriptive statistics
of child--robot conversations. The dataset comprises 1,551
conversational turns across 185 dialogues collected from
16 children over 66 sessions in a real-world educational
setting. TPD denotes turns per dialogue and WPT denotes
words per turn. Values are reported as mean $\pm$ standard
deviation. Aggregated TPD and WPT statistics are calculated
across all dialogues and eligible speaker turns, respectively.}
        \label{tab:chri-di_demographics}
    \end{table*}
}

\subsubsection{Participants and Descriptive Statistics} In total, we collected $185$ multi-turn child-agent conversations from the study. The video clips of these $185$ child-robot dialogic interactions were transcribed by humans through a professional human transcription service platform (Rev \citep{revtranscript2026}). From the transcriptions, we identify $1551$ unique speaker turns, with $751$ child's turn and $800$ turns from the robot CA. Overall, the dataset contains $11.56$ multi-turn dialog from each child on average; within each dialog, children and robot's turn-exchange are roughly balanced, with children having $4.06$ turns and robots $4.32$ turns on average. Additionally, children's words per turn tends to be shorter, $6.17$ words per turn on average, while robot's turn typically have $17.05$ words because it often involves multiple dialog acts (e.g., affirmation and follow-up question). We also note that children's turn-taking behaviors are vastly different across individual, thus, Table~\ref{tab:chri-di_demographics} reports the individual level descriptive statistics of children's turn-taking behaviors and their demographics information. 

\subsection{Qualitative Methods}
Similar to previous work on Conversational Agency in AAC research \citep{valenciaConversationalAgencyAugmentative2020}, we study children's participation and technical agency by using \textit{Conversational Analysis} to annotate the communicative functions of each turn in the conversational exchange. Conversational analysis has been an effective tool for studying children's conversational behaviors with CAs \citep{liSaidKnightNot2024, oh2025hey}, as it leverages codes developed in human-human communication and offers a structured view of specific conversational behaviors. To qualitatively understand children's conversational behaviors for RQ1, we treat each speaker turn as the unit of analysis and code both speakers' dialogue acts (DA) and adjacency pairs (AP) using an established linguistic codebook (see appendix~\ref{app:cams_codebook}), the Conversational Analysis Modeling Schema (CAMS) \citep{duranInterannotatorAgreementUsing2022}. CAMS produces AP-type labels; each AP-type contains two sets: the DA label and the AP label. The 27 DA labels included in CAMS are derived from the common, context-independent labeling schema DiAML. CAMS categorizes DA into several broader communicative functions (CFs). It is worth-noting that each turn might contain multiple CFs if the turn has several utterances with different functions (i.e., answering a preceding question then asked a question). This helps us understand the overall ``conversational role'' that children and the robot play in the conversation. Two coders independently followed the codebook to code 20\% of the data, and inter-rater reliability (IRR) was computed with Cohen's Kappa \citep{mchugh2012interrater}. Based on a widely used reference for kappa statistics \citep{mchugh2012interrater}, the IRR indicates moderate to strong agreement among coders for the Communicative Function ($k=0.820$), Dialogue Act ($k=0.692$), and Adjacency Pair ($k=0.751$) labels. As CAMS is a comprehensive coding method, we did not iterate on the codebook. Finally, one coder completed the coding of all the rest of the data.

For RQ2, we annotate the occurrences of communication breakdowns and children's repair. To do so, we adapted the Breakdown Coding System (BCS) codebook used in \citep{liSaidKnightNot2024} for our dataset. Since our focus is on children's ability to repair, we only consider breakdowns caused by the CA's behavior (i.e., breakdowns due to children's lack-of-context utterances that require the agent's repair are excluded from our analysis). One coder watched the entire set of interaction video clips and developed the first codebook from BCS, with additional relevant breakdowns in our interaction. The codebook included three types of breakdowns: \textit{auditory issues}, \textit{complex utterances}, and \textit{turn-taking breakdowns}. For each breakdown, we further annotate whether children attempted repair and the type of repair strategy. The full codebook, including repair strategies and examples, is provided in appendix~\ref{app:bcs_codebook}. Two coders annotated 20\% of the data using the codebook and discussed the codes to resolve differences. The IRR was computed, yielding Cohen's $k=0.884$, suggesting moderate to strong agreement among two coders. 

For RQ3, we rely on the interaction log and identify which conversational interaction is triggered by children's usage of the question button.

\section{Findings}

\subsection{RQ1: CA Design and Children's Agency in Conversational Participation}
\subsubsection{Technical Agency} Children's overall conversational participation is understood by their turn-taking count, turn-taking ratio, and predominant conversational role. Their exercise of technical agency is understood by their use of dialog acts that starts an exchange with initiation (e.g., question, greeting, invitation, or request). Further, we analyzed children's response quality to understand how agent's turn-taking influences their preparation and production within a speaking turn.

\begin{figure}[ht!]
    \centering
    \includegraphics[width=\linewidth]{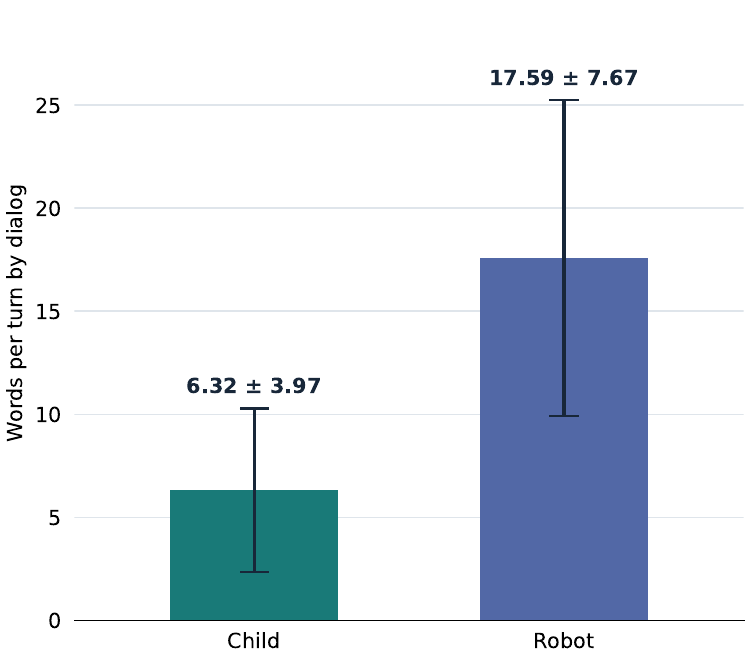}
    \captionsetup{width=\linewidth}
    \caption{The words per turn on the dialog level between child and the robot CA. Children at age 5 to 6 have much shorter turns, while robot CA have much longer utterances during conversational turn-taking. }
    \label{fig:wpt_child-robot}
\end{figure}

\noindent\textbf{Children's Turn-taking Behaviors}
We calculate child-robot turn-taking ratio and word per turn on the dialog-level (WPT/D) to equally weight each dialog without being biased by the turn-per-dialog (i.e., Table~\ref{tab:chri-di_demographics} shows turn-level aggregation). In other words, the speaker's WPT/D is calculated by $\frac{1}{N_{d}} \sum_{i=1}^{N_d} \frac{Words_{i}}{Turns_{i}}$, where $N_d$ is the total set of dialogs with a valid speaker turn. Overall, we found that children had a balanced turn-exchange with the robot CA with children's mean turn share at $51.58\%$ ($\sigma=13.87\%$). However, robot CA's word per turn on the dialog level almost tripled children's word per turn, as shown in Fig.~\ref{fig:wpt_child-robot}

\noindent\textbf{Children's Contribution Type and Participating Role}
To qualitatively understand children's conversational participation, we report the distribution of the speaker's communicative functions (CFs) rather than all of the granular dialog acts (DAs) as not all CAMS DA labels are relevant to our discussion. Further, we identified the frequency, and from \textit{which speaker}, First Part Pairs (FPPs) are produced as a way to understand children's participating role. In Adjacency Pair (AP), FPPs are initiating actions that expects a corresponding response from the other speaker (e.g., question-answer, greeting-greeting). 

\begin{figure}[ht!]
    \centering
    \includegraphics[width=\linewidth]{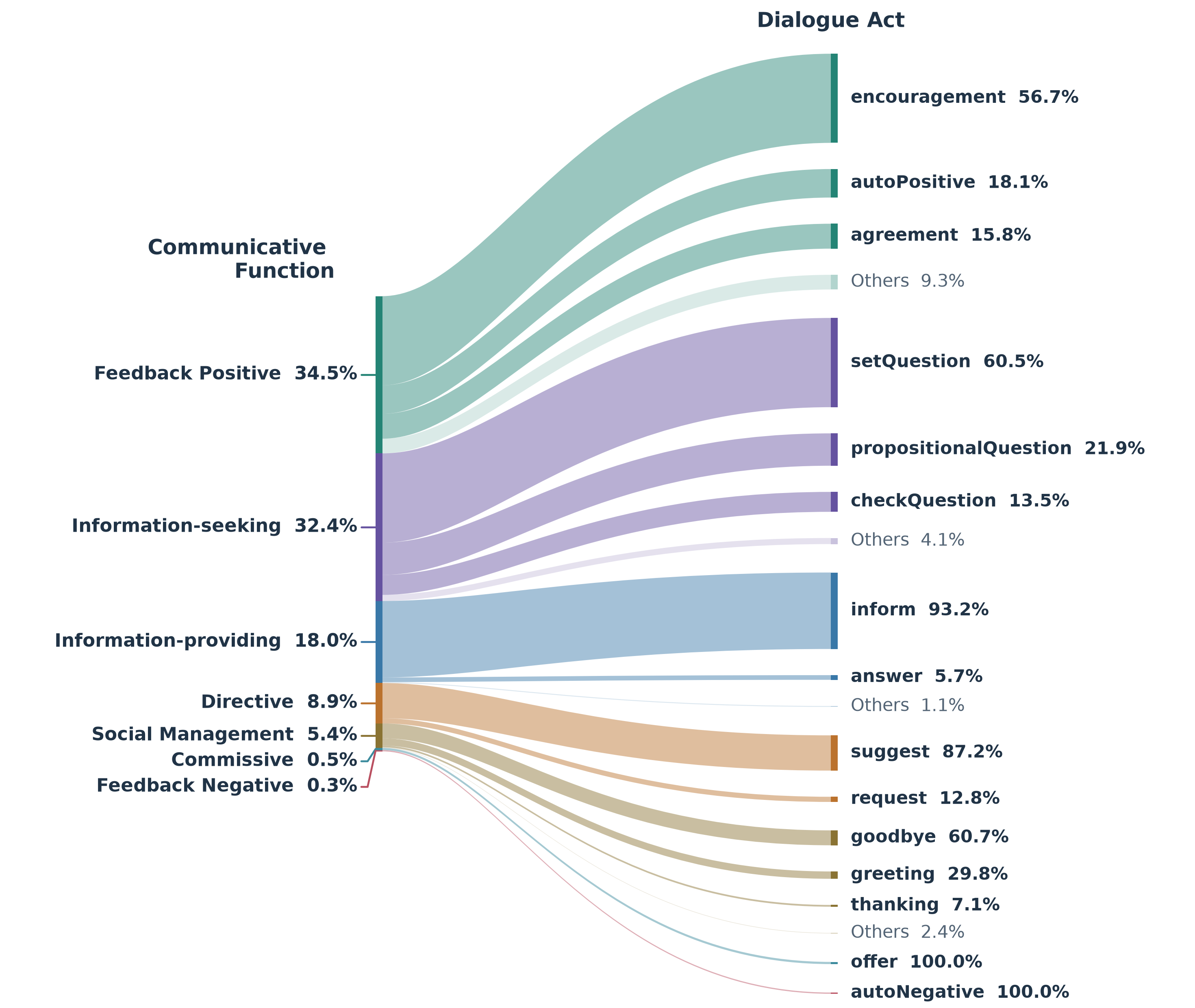}
    \captionsetup{width=\linewidth}
    \caption{The distribution of robot CA's communicative function and corresponding dialogue act in the data corpus. Feedback-positive, information-providing, and information-seeking dialogue acts constitute the majority of the CA's turns.}
    \label{fig:robot_cf_da}
\end{figure}

\begin{figure}[ht!]
    \centering
    \includegraphics[width=\linewidth]{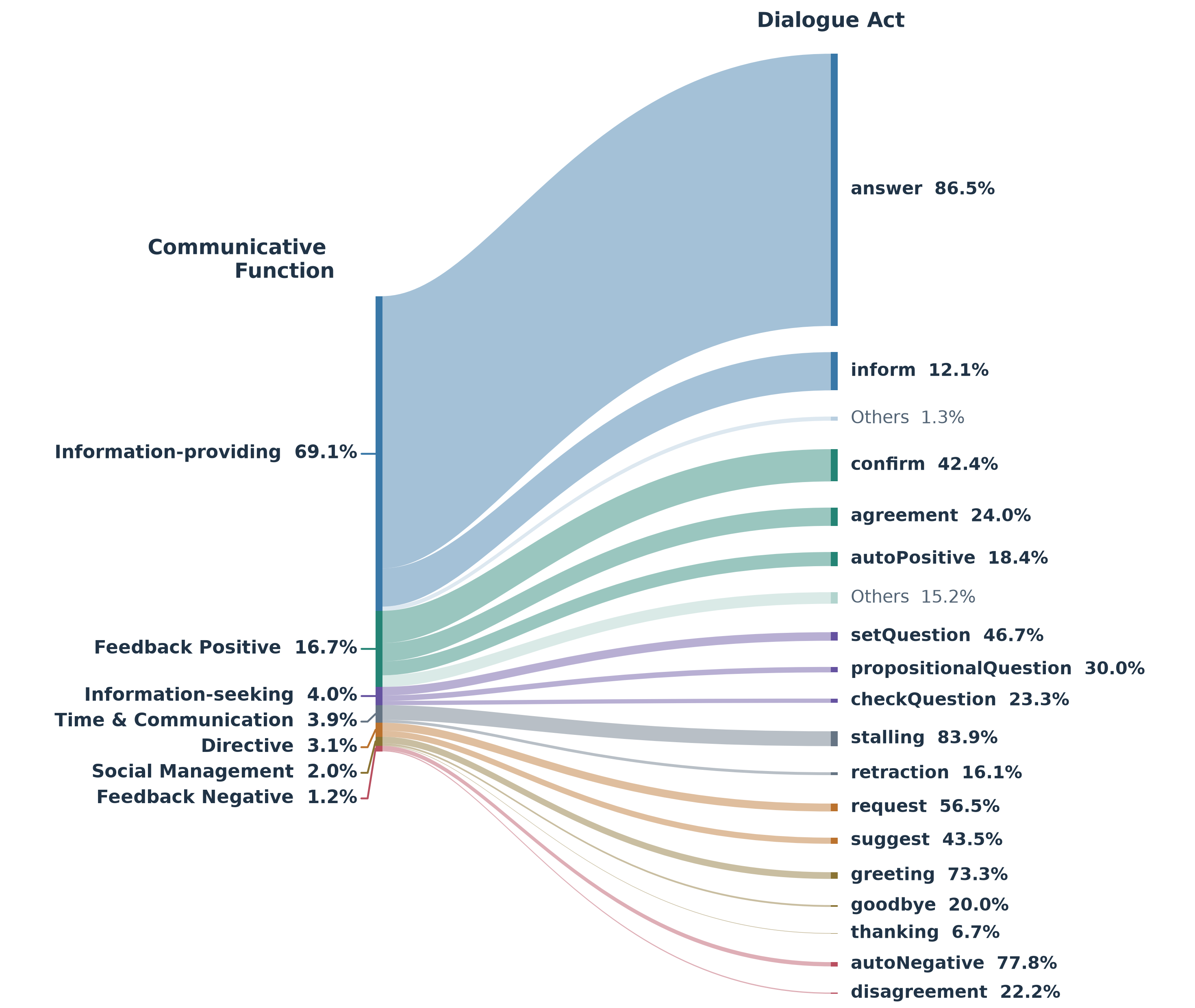}
    \captionsetup{width=\linewidth}
    \caption{The distribution of children's communicative function and corresponding dialogue act in the data corpus. Information-providing constitutes 69.1\% of children's dialogue acts, suggesting children's ``responsive'' role in child-agent conversations.}
    \label{fig:child_cf_da}
\end{figure}

The distribution of the communicative behaviors by the robot CA and the child are depicted in Fig.~\ref{fig:robot_cf_da} and \ref{fig:child_cf_da}. Fig.~\ref{fig:robot_cf_da} shows that the robot CA's communicative behaviors mostly constitute giving positive feedback, information-seeking, and information-providing. It is worth pointing out that the robot CA's \textit{Feedback Negative} are responses that indicate failures to understand (e.g., ``I did not catch what you are saying.'') rather than other negative dialogue acts. The robot CA's behaviors are expected as the conversational strategies designed to support and scaffold children's discussion. Children's communicative behaviors mostly constitute the responsive types, such as information-providing and positive feedback.  

Among the $1551$ speaker turns, we identified $551$ turns as FPPs with $64$ coming from children and $487$ coming from the robot CA. The detailed ratio of FPPs to speaker turns are presented in Table \ref{tab:speaker_fpp_rr}. Over half of the robot CA's turns ($60.9$\%) involve an initializing action that expects a response from the child. This partially explains why responsive dialog acts (i.e., information-providing) are the most prevalent in children's communicative behaviors. In contrast, only $8.5$\% of children's turns involve an active FPP. It is likely that children's passive participating role is caused by the CA's overt proactivity with initiating communicative acts (e.g., follow-up questions). This can be supported by children's responsive rate (RR) to the robot CA's FPP.  We coded whether a FPP had a SPP (Second Pair Part; i.e., a response to the initiating conversational action) following CAMS instruction. According to the \textit{conditional relevance} rule, noticeable absences of SPP are coded when a matching response to the FPP fails to happen in the consecutive turns. We first focused on the robot FPPs and children's responsive behavior. The results show that children's RR to robot FPPs is around $75.2$\% in the data corpus, which suggests that children are responsive to the robot CA's follow-up questions to extend their answers and engage in multi-turn conversations around the topic. Additionally, robot CA's RR to children's FPP remains low ($48.4\%$) due to technical issues (e.g., wrong ASR), which might also contribute to children's overall low FPP attempts. Next, we analyze the quality of children's responses to the robot CA's follow-up questions. 

\begin{table}[ht!]
    \rmfamily
    \centering
    \begin{tabular}{c|c|c}
        \textbf{Speaker} &
        {\textbf{Turn Ratio}}  &
        {\textbf{Response Rate}} \\
        \hline
        {Robot-FPP} & $60.9$\% ($487/800$) & $75.2$\% ($366/487$) \\
        {Child-FPP} & $8.5$\% ($64/751$) & $48.4$\% ($31/64$)  \\
        \Xhline{2\arrayrulewidth}
    \end{tabular}
    \captionsetup{width=\linewidth}
    \caption{The overall ratio of FPP (first pair part) to a speaker's total turns and the response rate from the other speaker (FPPs with a matching SPP). Overall, children's initiation-driven behaviors are infrequent, while $60.9$\% of robot CA's turns have an initiative-driven intent (e.g., questions).}
    \label{tab:speaker_fpp_rr}
\end{table}

\noindent\textbf{Children's Responsive Behaviors and Response Quality} As shown above, children responded to the robot CA's FPP $75.2$\% of the time. The times they did not respond are often times when they spoke something completely irrelevant to the question itself (e.g., Robot: ``what do you think...?'', Child: ``Can we jump back to the story?''), or they remained silent. When children did respond, their responsive behaviors offer insights on \textit{whether} they can understand and respond to the CA's question, as well as what do they do \textit{when} they cannot. While previous work examined children's 
\textit{response accuracy }\citep{xuSameBenefitsDifferent2021}, our goal was to understand their \textit{response congruence}. The intuition is that incongruent responses are natural behaviors when the child cannot or do not wish to respond, which might represent design limitations/opportunities for the CA's scaffolding or cooperation. 

We employed an inductive coding approach, Inductive Qualitative Content Analysis (ICA), to ground types of response congruence from our data corpus. ICA is a qualitative method often used to build a system of categorizes from raw data \cite{elo2008qualitative}. For this part, our unit of analysis is an adjacent pair (AP) from robot CA FPP and child SPP. First, one coder familiarizes the data corpus by read over the entire APs. Then, they write notes for each data entry on whether the SPP is congruent and in what way is it not congruent with the robot CA's FPP. To generate a codebook, the coder combines similar or related initial codes into a final set, with descriptions of each code. Then, a second coder follows the codebook and apply it to $30$\% of the data (randomly sampled) to verify its feasibility. The two coders discusses discrepancies until reach consensus on the final codebook, which is applied to the rest of the data by the initial coder. In the end, we identified the following types of children's response congruence: 
\begin{itemize}
    \item \textit{Preferred}: Responses that are congruent, relevant, and directly ananswer to the question. For instance, Robot: ``What do you think Jabari is imagining?''; Child: ``To do a cannonball.''
    \item \textit{Non-aligned}: Responses that attempt to answer the question but is not relevant to what the question is asking. For instance, Robot: ``What about the dark is tricky for you?''; Child: ``Yeah.''
    \item \textit{Partial Answers}: Responses that partially address the question but not entirely. For instance, Robot: ``Have you ever tidied your toys or helped set the table?''; Child: ``Yeah.''
    \item \textit{Epistemic}: Responses that reflect one's epistemic state. For instance, Child: ``I don't know.''
    \item \textit{Refusal}: Responses that indicates a clear refusal to answer to the CA's question. For instance, Robot: ``Do you want to talk about that question together?''; Child: ``No.''
\end{itemize}

\begin{figure}
    \centering
    \includegraphics[width=\linewidth]{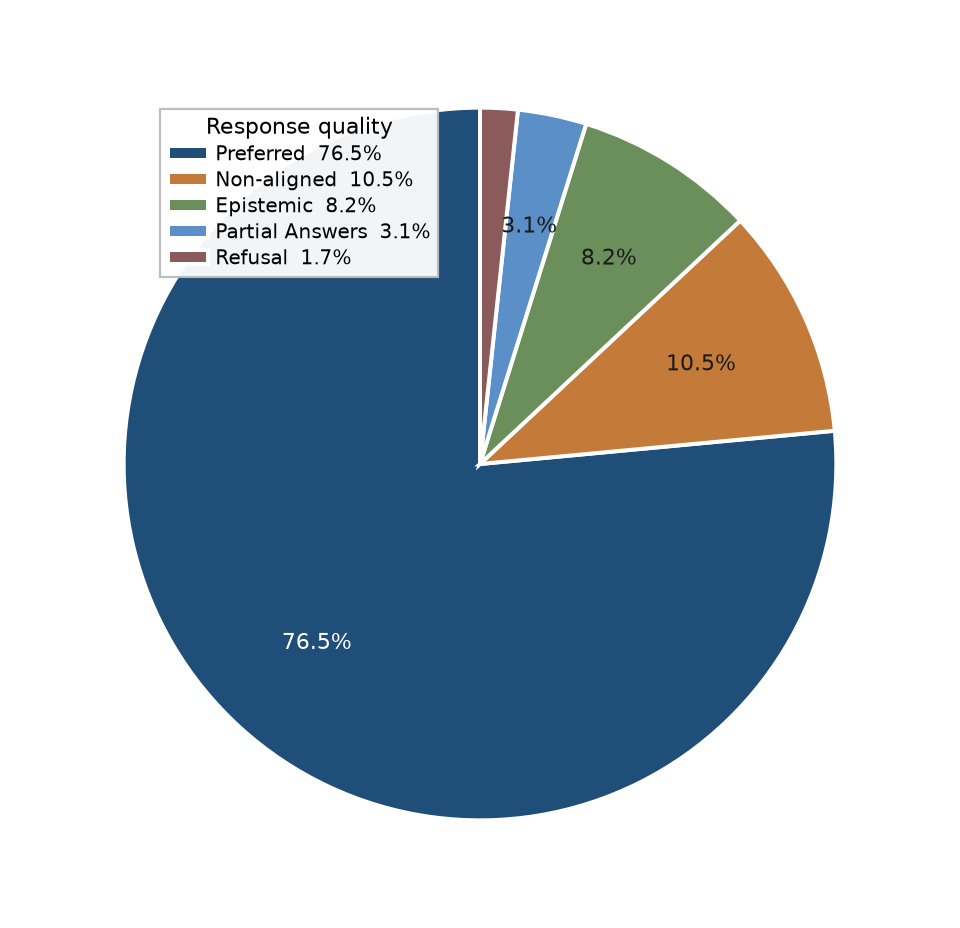}
    \caption{Distribution of children's response quality to the CA's follow-up questions. In most cases, children were able to provide a congruent response to the agent's questions.}
    \label{fig:child_response_quality}
\end{figure}

Fig.~\ref{fig:child_response_quality} shows the distribution of the quality of children's responses. Overall, children's responses are congruent and relevant to the CA's questions most of the time ($76.5$\%). The rest of the responses represent different cases where children did not or were unable to answer congruently. In $3.1$\% of the cases, children provided a partial response to the agent's question. For instance, when asked ``Do you remember what the wolf did to the other pigs' houses?'', P16 responded with ``Yes.'' without explaining what did the wolf do (i.e., blow out their houses). The robot CA did not probe the child to recall more details, instead, it give away the answer to the current question rather than scaffolding the child to answer (Robot: ``Great. So what do you think the third little pig might do differently to help his brothers \textit{not get their houses blown out}?''). In some other cases, the CA might ask multiple nested questions in one, to which young children might have a hard time giving a full response. \textbf{Beyond the linguistic complexity, designing CA for children should consider the previous patterns of their responses to determine at what level of question complexity they can engage and how should a robot scaffold based on their responses.}

Another finding is that \textbf{children might give non-aligned responses to the CA that are not related to what was asked or the type of question asked}. In $10.5$\% of cases, children responded to the agent's question with a mismatched response, despite having a clear intent to respond. For instance, we found that children might give coping responses and are likely to use the same strategy several times. When asked ``What did the third little pig do to make the house tougher?'', P16 responded with ``Yeah.''; similar coping responses (``Yes'', ``Yeah'') are observed from the same participant several times. The current CA cannot fully capture those incidents, often accepting them as valid answers and continuing with the conversation. However, those non-aligned responses might indicate children's disinterest in the conversation, thus ``escaping'' participation with a perfunctory response, or that they did not fully understand or misunderstood the agent's question. As conversational agents become ubiquitous among children, it is important to cultivate children's metacognitive skills to monitor and act on when they wish to continue/end the conversation with the agent, and when they need more elaboration from the agent before responding. In the case of lost interest, the evidence from the responses suggests that \textbf{some children are more able to exercise refusal than others}. The $1.7$\% refusal responses are instances in which the child declined the agent's invitation to discuss; for instance, when asked, ``Hey, do you want to talk about this question together?'', P01 rejected the invitation with a ``No'' and went back to the storybook reading. 

Additionally, we find that \textbf{some children are able to express their epistemic status when they do not know how to respond to the CA's follow-up question}, which often triggers the CA's strategy to acknowledge, offer help, or alter the question. $8.2$\% of children's responses were to express their epistemic status. \textbf{However, children's epistemic status might not always be a help-seeking cue; in some cases, it might indicate that the challenge of the question is too much for them}. For instance, in the following example, the CA asked a prediction question, which might be difficult for young children to understand based on their developmental stage. P03's response indicated that this might be too challenging for them and that they requested help; however, the CA was unable to capture it.
\begin{quote}
    Robot: ``What do you think they might do next together?'' 
    \newline
    P03: ``I don't know. Just tell me, Jibo.''
    \newline
    Robot: ``Yeah...I'm listening.''
    \newline
    P03: ``Let's go back to the story.''
\end{quote}

Overall, from children's responsive behaviors, especially when they were unable to provide congruent answers to the question, we find that children have different ways of expressing their inability to answer or their disinterest in answering. Additionally, children's incongruent responses have different implications for their understanding of the question, and for the types of questions they can respond to. Without the ability to adapt to those individual needs, CA with generic pedagogical or scaffolding strategies might only be able to facilitate children who have more advanced conversational development and language usage, while undermining the needs of others. In other words, \textbf{agent's conversational strategy for scaffolding children's understanding and responsive behaviors is not one-size-fits-all; it requires understanding the child's developmental, cognitive, linguistic, and emotional states in order to balance cognitive scaffolding with an appropriate level of perceived challenge.}

\subsubsection{Colloquial Agency}
\begin{figure}[ht!]
    \centering
    \includegraphics[width=\linewidth]{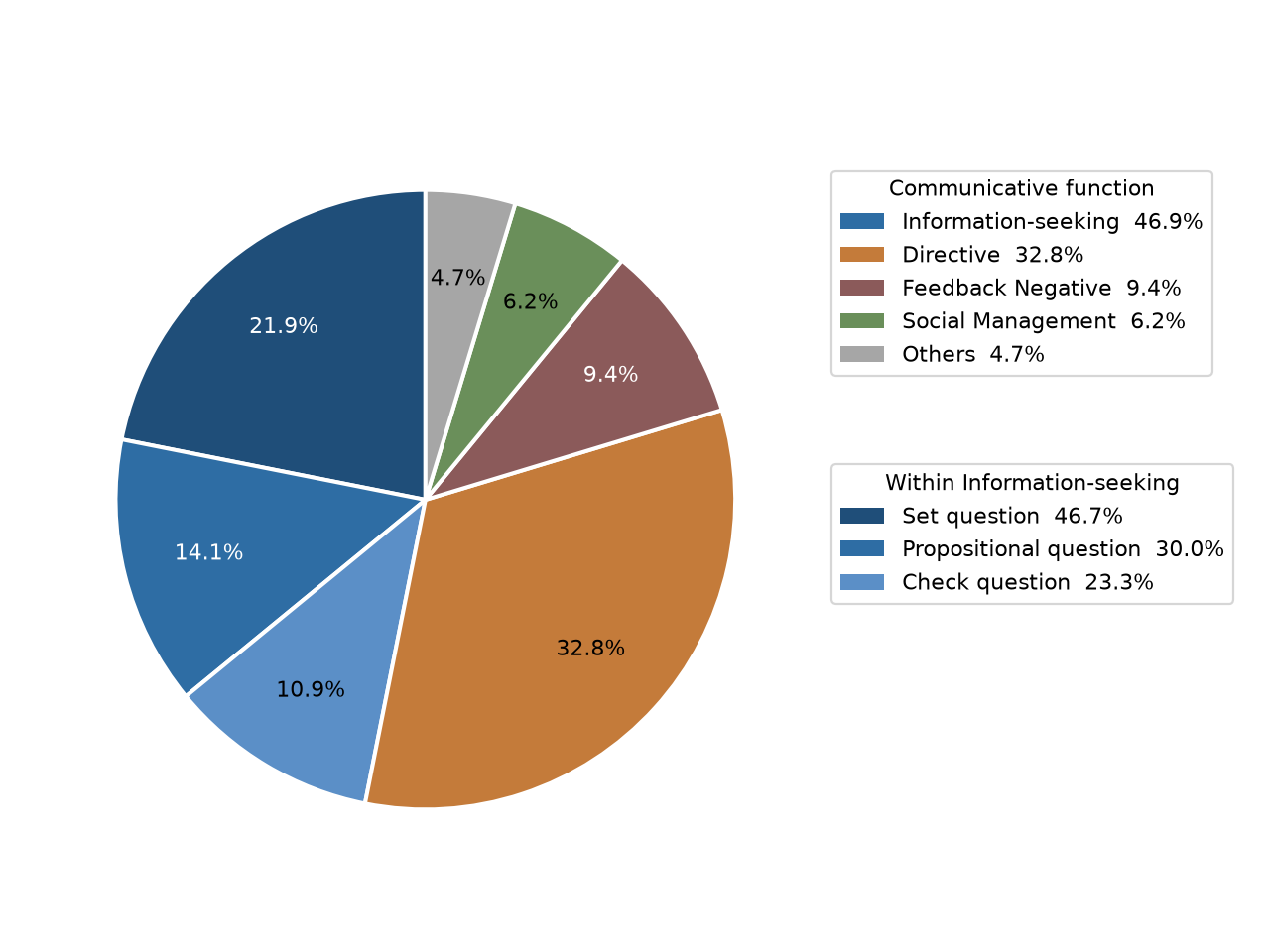}
    \captionsetup{width=\linewidth}
    \caption{A detailed breakdown of children's initiative-driven communicative behaviors in the data corpus. The figure shows that, almost half the time, children's initiative-driven behaviors are information-seeking. The second primary category is directive behaviors such as requesting the robot CA or making suggestions. }
    \label{fig:child_fpp_pie}
\end{figure}

We understand children's colloquial agency in conversational interactions by their initiative-driven communicative behaviors. We observe $64$ child-initiated FPPs, and their communicative functions are shown in Fig.~\ref{fig:child_fpp_pie}. Children's initiative-driven behaviors are diversified, with the majority around information-seeking ($46.9\%$) and directive ($32.8\%$) behaviors. The feedback negative ($9.4\%$) are all cases where children are indicating they did not understand the robot's speech (e.g., ``What did you say, [robot]?'').  We find that \textbf{children's active information-seeking behaviors are highly variable across individuals}. Only part of the cohort ($8$ out of $16$) shows information-seeking behaviors, with some being much more active than others. The variance can result from several intra-personal (e.g., temperament, language abilities) and social factors (e.g., CA's perceived ability), which are beyond what can be captured in the current study, motivating future cross-sectional studies that compares demographic profiles in CRI. 

We find that \textbf{children use questions to clarify communication with the CA when they are uncertain}. For instance, when P05 did not catch what the CA said, they asked, ``All right. Did you say tide wave?'' Sometimes, \textbf{children's active information-seeking is intentional behavior to clarify their confusion about the storybook content, showing active learning}. For instance, P11 initially gave an incorrect answer to the prompt, and the CA probed the child with a polar question with additional hints. Instead of responding to the robot, the child reflected and asked the robot a question about their confusion. 

\begin{quote}
    Prompt from the Tablet: ``Why do you think CJ dropped the coin in the man's hat before he got off the bus?''
    \newline
    P11: ``I think the coin was in [his] pocket and it fell down off the pocket.''
    \newline
    ...
    \newline
    Robot: ``Do you think maybe CJ decided to leave it there on purpose once he saw the old man?'' 
    \newline
    P11: ``I [need] to think more.''
    \newline
    P11: ``Actually, I have a question. The question is that [who] the hat was for.''
    \newline
    Robot: ``Ah, good question. The hat belonged to the man who was playing the music. Do you think he was using it to collect something like tips or coins?''
\end{quote}

Additionally, we find that \textbf{children's information-seeking can be driven by their book curiosity, or their curiosity about the robot CA.} For instance, P12 asked ``what happens if the sprinklers don't work'' to the robot when they noticed the sprinklers in a storybook image about firefighters. In the following example, child P02's curiosity was directed to the agent when they saw the prompt. However, the agent's conversational strategy was designed to ``stick'' to the original question if the topic went off track, resulting in a non-cooperative response to the child's curiosity.  
\begin{quote}
    Prompt from the Tablet: ``If you had a special voice like Molly Lou Melon, what songs would you sing and why?''
    \newline
    P02: ``Hey [Robot], what song do you like?'' 
    \newline
    Robot: ``Oh, that's a fun question. You could sing any song you really love.''
\end{quote}

Overall, children display active communicative behaviors to help their understanding of the content and curiosity instead of just passively answering; however, their ability to do so varies greatly, with some children mostly being ``responsive'' to the agent. Additionally, we found that CA's responsive rate to children's initiative-driven behaviors remains low, as suggested by the $48.4$\% rate with matching SPP in Table \ref{tab:speaker_fpp_rr}. This is often caused by the limitations of Automatic Speech Recognition (ASR) and the CA failing to register the child's question. However, we observed that children rarely re-attempt question asking if such failure occurs, and the failed attempt might further hinder children's future information-seeking behaviors. In other cases, the agent's failure to respond might be restricted by its conversational strategy. Although restricting conversational topics is helpful in guardrailing conversational agents for children, it might also be too restrictive for children's creative and curious wanders. Recognizing the safe bounds for supporting curiosity without causing harm is important for promoting children's active inquiries. In addition, our results suggest that most children did not display active information seeking during a learning conversation, unlike prior research with explicit question elicitation probes \citep{unlutabak2025children}. Although this may be a result of multiple factors (i.e., intrapersonal, social, and conversational contexts), \textbf{future CA should explore more designs that promote active learning and children's proactive conversational participation beyond the agent's question asking and response facilitation.}

\subsection{RQ2: CA Design and Children's Agency After Communication Breakdowns}
\subsubsection{Technical Agency} 
\begin{figure}[h]
   \begin{minipage}{0.48\linewidth}
    \centering
    \includegraphics[width=1.0\linewidth]{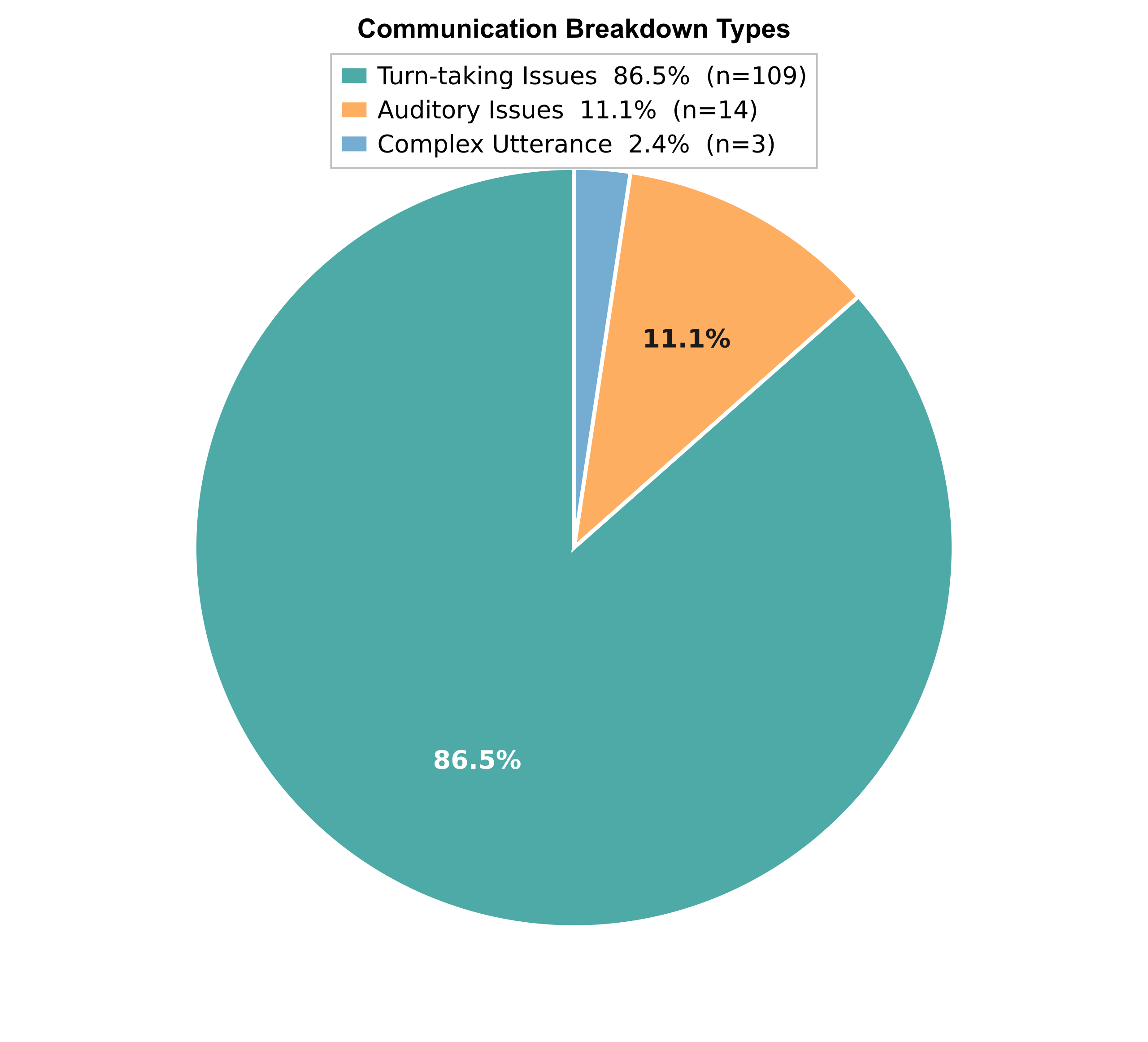}
    \subcaption{The distribution of breakdown types in our study corpus.}
    \label{fig:communication_breakdown_pie}
   \end{minipage}
   \begin{minipage}{0.48\linewidth}
     \centering
     \includegraphics[width=1.0\linewidth]{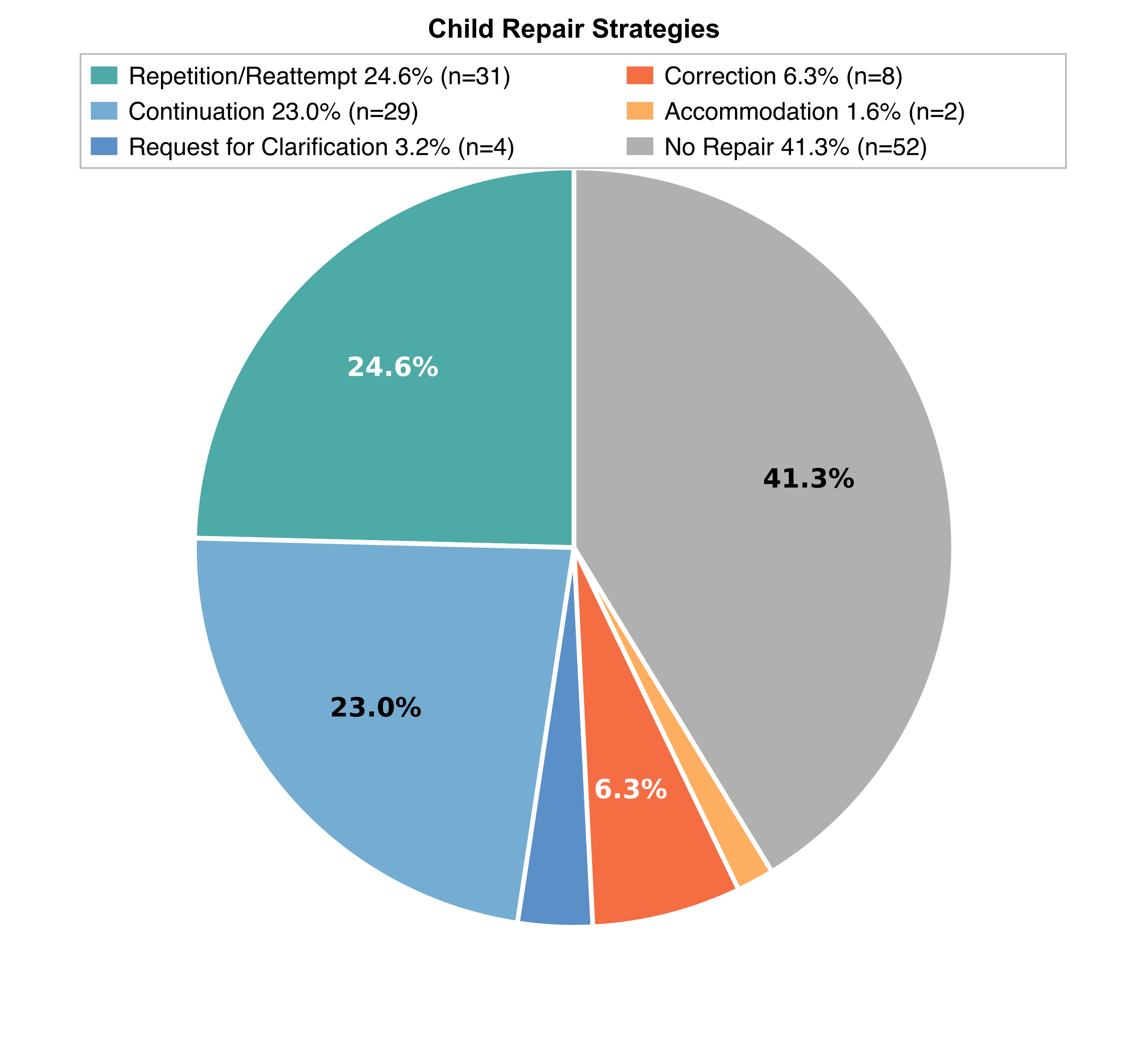}
     \subcaption{The distribution of children's repair strategies during turn-taking breakdowns.}
     \label{fig:child_repair_pie}
   \end{minipage}\hfill
   \captionsetup{width=\linewidth}
    \caption{Building off an existing coding schema for communication breakdowns, we analyze how children repair different breakdowns. On the left is the distribution of breakdown types. Turn-taking related breakdowns constitutes the majority of the occurrence. On the right shows how children repaired. Our data shows that children attempted repair after half of the identified communication breakdowns. }
\end{figure}

Here, we examine children’s conversational repair attempts following communication breakdowns as an exercise of technical agency to restore their standing and participation in the conversation. Across the study corpus, we identified $126$ instances of communication breakdown; their distributions are shown in Fig.~\ref{fig:communication_breakdown_pie}. Turn-taking-related issues were the most common source of breakdown. These breakdowns occurred when turns were exchanged at inappropriate times, such as when the agent interrupted the child or provided insufficient time for the child to respond. Although the robot CA's turn-taking mechanism enabled more contingent turn exchange, this flexibility may also place greater demands on children’s own turn-management abilities, such as recognizing the agent’s turn completion and maintaining the conversational floor. Flexible turn-taking may therefore introduce greater uncertainty into turn transitions for children's developing conversational capabilities. These findings reveal a broader limitation of current CAs: \textbf{the robot CA's greater flexibility alone cannot ensures successful turn coordination without adapting to individual children’s turn-taking behaviors and abilities}. Next, we focus on how children recover from such instances. 

Children employed a variety of repair strategies to recover from communication breakdowns. Fig.~\ref{fig:child_repair_pie} shows that children repaired $58.7$\% of the time when a breakdown happened. In $47.6$\% breakdowns, children asserted what they wish to say by repeating or continuing their utterance. Those are mostly breakdowns related to turn-taking issues that interrupted the child's speech or auditory issues where the robot failed to capture what the child said. In other cases, children might attempt to correct the robot CA's behavior by ``sanctioning'' the robot's inappropriate turn-taking. For instance, during a communication breakdown, P05 pointed out that they had not finished their turn, and the robot reacted to the child's sanctioning with an apology and gave the conversational floor to the child.
\begin{quote}
    P05: ``Maybe playing tag-'' (Interrupted by the Robot)
    \newline
    Robot: ``Maybe they played hide and seek or raced each other. What kind of adventures do you think they had running around?''
    \newline
    P05: ``I didn't finish my sentence.'' (Correction)
    \newline
    Robot: ``Whoops, my bad. Go ahead. I'm listening. What were you going to say?'' 
    \newline
    P05: ``I think they will want to play tag or something like that.''
\end{quote}

In a previous study on communicative breakdown and repair with Gen-AI using voice agent has reported a less then $40\%$ repair rate, in sharp contrast compared to repair with a human adult at $80\%$ \cite{liSaidKnightNot2024}. Our data shows a slightly higher rate of almost $60\%$. Such different might suggest an ontological difference between physically embodied CA versus a voice agent on children's repair attempt, a follow-up experiment could exam this with a comparative study. In addition to the embodiment, the interaction in our study is qualitatively different than the previous work, as we exam continuous, multi-turn conversational dynamics with certain turn-taking affordances. Thus, another possibility might be that certain breakdowns (i.e., turn-taking issues) are time-sensitive, and that children’s opportunities for repair can be afforded/constrained by the CA’s turn-taking design. In other words, when the robot CA afford yielding the conversational floor after such breakdowns, the child might be more support to seize the ``moment'' to repair turn-taking breakdowns. In the next part, we discuss findings related to how well agents supported children's repair.

\subsubsection{Colloquial Agency}
Children's repair requires the agent's \textit{uptake} in accordance with the cooperative rules of the interactional ritual; without such uptake, children's repair attempts face \textit{uptake vulnerability} and may fail to restore their place in the conversation. However, we find that \textbf{children's repair attempts can fail to receive effective uptake because of the agent's \textit{performative cooperation}: the agent displays cooperation without adequately recognizing and adapting to the child's underlying repair needs}. In one instance of misunderstanding, P18 explicitly pointed out the agent's misunderstanding, which the agent acknowledged. Yet rather than asking the child to clarify what they intended to say, the agent immediately offered another incorrect guess. The agent thus appeared responsive to the child's repair while failing to act on it effectively, ultimately leading the child to accommodate the agent's interpretation despite never having said ``dollhouse.'' In fact, we found that children often make multiple attempts to repair a breakdown until it finally works, especially when the CA makes ASR or turn-taking errors.  
\begin{quote}
    P05: ``I have...''
    \newline
    ...
    \newline
    Robot: ``Oh, cool. A teapot...What made you think of that?''
    \newline
    P05: ``I didn't even say a [teapot].'' (Correction)
    \newline
    Robot: ``Oops, my bad. You're right. You said a dollhouse… What would you do with the dollhouse if you were that mouse?'' (Failed Repair: the child did not say dollhouse either)
    \newline
    P05: ``I would definitely play with it.'' (Accommodation)
\end{quote}

In other cases, \textit{performative cooperation} arose from the agent's limited capacity to adapt its interactional behavior to the child's expressed needs. For instance, P11 repeatedly indicated that they needed more time to think. Although the agent verbally acknowledged this need, it could not temporally adapt its turn-taking behavior. Instead of yielding time to the child, it persistently offered prompts and assistance. While recent developments in conversational AI have begun to support user-directed turn-holding \citep{thinkingmachines2026interactionmodels}, \textbf{conversational agents may still undermine children's agency during communication breakdowns when their cooperation remains performative—acknowledging children's needs without making the interactional adaptations necessary to address them}.
\begin{quote}
    Robot: ``Maybe it'll be something fun, like hearing [Nana's] stories or meeting someone interesting, like that sunglass man. What do you think?''
    \newline
    P11: ``I have to think a little bit.'' (Correction)
    \newline
    Robot: ``Take your time, no rush. I'm right here when you're ready... What's popping into your head so far?'' (Failed Support)
    \newline
    P11: ``Something is not happening, but I have to think again...'' (Correction)
    \newline
    Robot: ``That's totally okay. Let's think together. How do you feel about seeing all those people [Nana] talks about...?''
\end{quote}

\subsection{RQ3: Children's Interaction Propensity} We understand children's \textit{interaction propensity} based on their self-initiated behaviors to interact with the robot CA. As mentioned before, in addition to the pre-defined set of automatically triggered dialogic prompts, children have the option to initiate a dialogic prompt at every page in a storybook reading. We use this as a behavioral cue of children's willingness to converse with the robot CA. 

First, we calculate the number of automatic and self-initiated prompts. There is an average of $3.3$ automatic prompts ($\sigma=1.1$) and $1.1$ child-initiated prompts ($\sigma=2.3$) per session. However, as we do not have a baseline to compare with, we refer to the data from a pilot study conducted in the same school. The pilot was a shorter, month-long study conducted in Summer 2025, with a robot CA that supports multi-turn conversations without the turn-taking mechanics (i.e., time contingency, turn-yielding). In other words, the robot CA in the pilot is the equivalent version with a strict, one-speaker per turn conversational mechanics. More details of the pilot study and participants information can be find in the Appendix~\ref{app:pilot_study}. In the pilot program ($N=12$, $No. sessions = 3$), the automatic prompts were similar ($\mu=3.2$, $\sigma=1.1$) as we used the same assets. However, children had more self-initiated prompts ($\mu=2.6$, $\sigma=3.3$) in the pilot program, than children with a more capable robot CA, enabled by advanced end-to-end conversational models. Although those two studies cannot be directly compared due to different cohorts and individual variance remain large \footnote{Although it is not the main part of the paper, we provide the description of the pilot program in the Appendix for references.}, using the pilot data as a reference point shows that more advanced conversational capability without need-tailored design might hinder children's interaction propensity.

\begin{figure}[h]
    \centering
    \includegraphics[width=\linewidth]{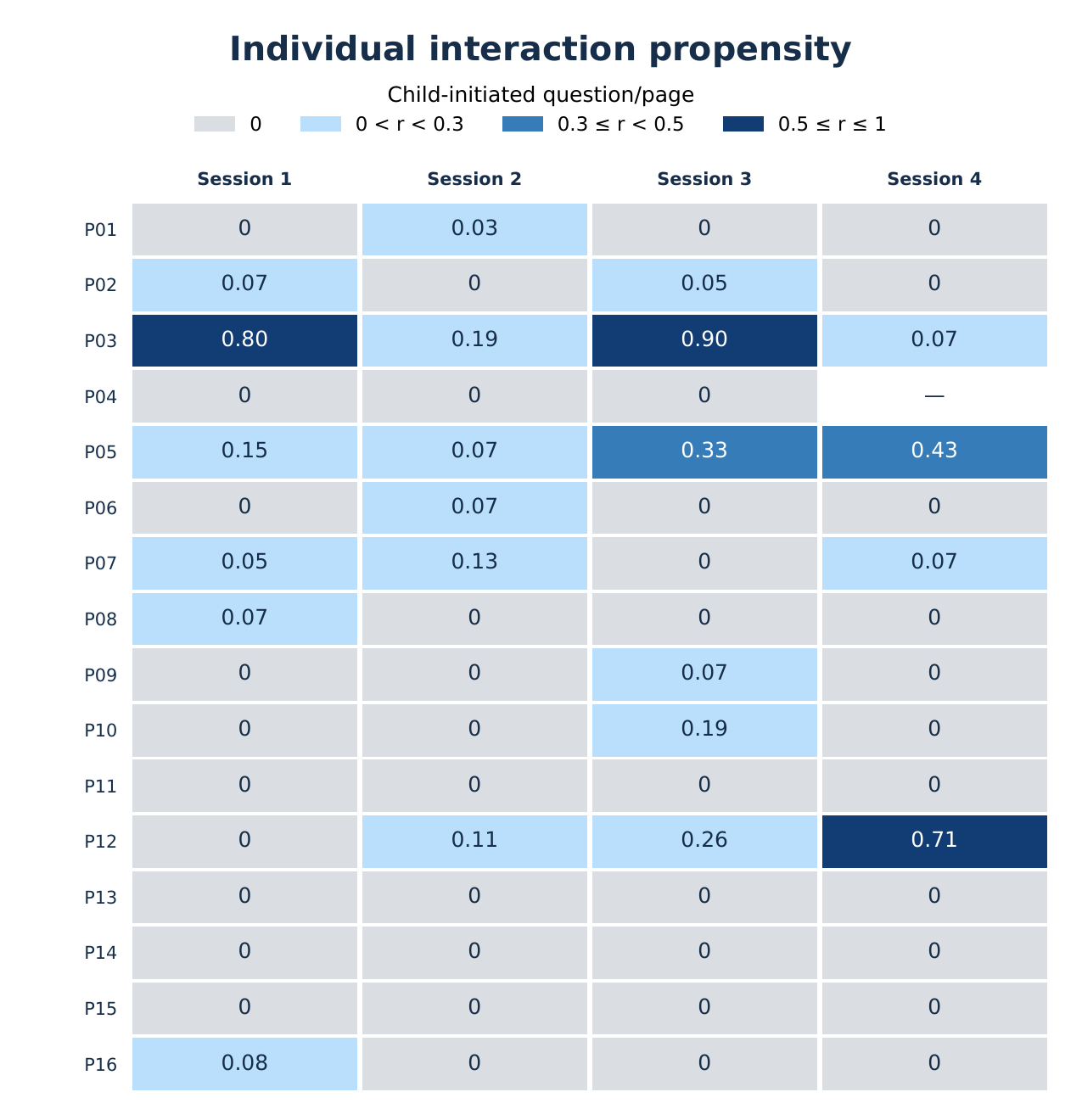}
    \captionsetup{width=\linewidth}    
    \caption{Individual interaction propensity across four reading sessions in the study, measured as the ratio of child-initiated questions to storybook page visits. Darker shades of blue indicate higher interaction propensity in that session. ``$-$'' indicate session not complete.}
    \label{fig:child_initiation_in_dialogic_reading}
\end{figure}

We then attend to the individual variance in interaction propensity and progression across sessions. Here, children's interaction propensity is calculated as their frequency to initiate a question, normalized by the total page number visited in that session, as in $r = \frac{Prompt_{child-init}}{Page_{visited}}, r \in [0, 1]$. Intuitively, $r=0.5$ means the child requested a conversational interaction every other page when reading the book. As most children only had $4$ sessions (only $3$ had $5$ sessions), we focus on the first four sessions and plot out children's interaction propensity in Fig~\ref{fig:child_initiation_in_dialogic_reading}. First, there is great individual variance across children on how much they initiate an interaction with the robot CA. Some children consistently never choose to initiate across the entire study (i.e., P04, P11, P13-P15). It is worth-noting that all children were demonstrated how to initiate an interaction and observed they can do it in the introduction session. Some children attempted to initiate in one sessions, often in the first or second session, and often very few attempts (i.e., $r < 0.3$), and decided not to attempt again. There are also some children who are more persistent at initiating interaction with the robot CA, often very frequently, such as P03 and P05.

\section{Discussion}
We engage with \citeauthor{gibsonSeizingMomentProblem2000}'s framework of conversational agency as an analytical lens for examining how children exercise agency in child–agent interaction. We operationalize this framework through conversational analysis to qualitatively characterize children’s communicative behaviors, complemented by metrics that capture how children exercise technical agency and respond to the agent’s conversational behaviors. We apply this approach to a case study of multi-turn educational conversational data corpus between children and robot CA, collected from a longitudinal, real-world study. Although the study focused on physically embodied agent, some design insights might be generalizable to other CAs, depending on the design specifications of the particular agent. 

In RQ1, our analysis identifies instances in which children actively participate in the conversation, for example, by pursuing their curiosity or initiating clarification of communication problems. However, such behaviors varied substantially across children and occurred relatively infrequently. This may partly be reflected by how the agent structures participation: while the robot CA's conversational scaffolding and pedagogical strategies successfully elicit responses from children by initiating behaviors (e.g., asking questions), it frequently positions children in a ``responsive'' role, where their contributions are constrained by the relevance of the agent’s preceding turn. This highlights a tension between using eliciting questions to promote more turn-taking and setting the ground for a conversational space that allows for children’s own inquiries and self-directed contributions. For instance, the agent could introduce conversation mechanics such as modeling open-ended utterances while prompting children to do so as well. Our qualitative analysis further reveals opportunities for agents to better support children when they cannot provide a congruent response (e.g., identifying non-aligned responses for proactive scaffolding), while exposing constraints on children’s participation that aggregate measures such as turn counts and turn ratios alone cannot capture.

In RQ2, we find that these conversational constraints become particularly consequential during communication breakdowns, where children’s ability to repair depends on the interactional affordances provided by the agent. Our qualitative findings show that robot CA often fail to uptake  children’s repair attempts due to \textit{performative cooperation}, and that failed attempts may discourage subsequent repair and instead lead children to accommodate the agent’s limitations. We position repair strategies as an important site of child agency: because communication breakdowns are an inevitable part of child–agent interaction, and supporting children’s attempts to clarify, reformulate, and restore their participation is critical to designing agents that preserve rather than constrain their conversational agency. 

Lastly, in RQ3, we examine children’s volitional choice to engage with the robot CA as an indicator of their willingness to participate in the conversational interaction. Leveraging a ad hoc comparison with a prior pilot study data from the same school (different cohort), we find that children initiated much less with the robot CA that offered flexible turn-taking. One possible explanation is that the greater predictability of structured turn-taking (slower response and strict one-speaker turns) was more important to children’s interaction experience than the increased temporal contingency afforded by faster, more flexible turn-taking. While these findings should not be interpreted as an experimental comparison between the two designs, they highlight an important issue in CA design: performance-driven metrics in advanced conversational technology might not always translate to better user experience, and that turn-taking count and turn exchange ratio itself are not a sufficient metric for perceived quality in multi-turn child-robot conversations. Future child–agent interaction studies should therefore provide opportunities for children to choose whether to initiate or continue interactions, complementing turn-taking metrics with measures that capture children’s volitional engagement across conversational agent designs.

\subsection{Designing Conversational Agents to Support Children's Agency}
Our exploratory analysis suggests that conversational agent design can shape children's conversational agency in ways not captured by overall turn-taking or word count. As a result, \textbf{we should carefully consider how the agent might impose conversational constraints that influence children's participation, and design to actively support their expression and language use.} More broadly, whether children can exercise their conversational agency can be viewed as the result of both individual child factors and the design of the agent. While \citeauthor{gibsonSeizingMomentProblem2000}'s theory provided a contextualized account of agency and is useful as an analytical or explanatory framework, its descriptive power does not touch upon important dimensions when considering \textit{supporting agency through design}. Instead, the contextualized model of agency can be supplemented with a design-focused agency framework. Thus, we leverage \citeauthor{brodAgencyDoesNot2026}'s three-step model and consider designing for children's conversational agency that goes beyond offering choices~\citep{brodAgencyDoesNot2026}. \citeauthor{brodAgencyDoesNot2026} proposed that supporting agency requires not only offering meaningful opportunities or options to the child (Step 1), but also considering the child's capabilities to make decisions (Step 2) and their capabilities to enact their decisions (Step 3). In the context of conversational agency, the child might face constraints on \textit{when} to speak, \textit{to whom} to speak, \textit{what} to say, and \textit{what to expect} from the agent. We propose guidelines for supporting children's agency with conversational AI, intended for CAI designers and researchers, both to inform agent design and as a framework for auditing how existing designs enable or constrain children's agency. We organize these guidelines by applying \citeauthor{brodAgencyDoesNot2026}'s questions to each facet of conversational decision-making.

\subsubsection{Supporting Children's Agency on When to Speak} Like in human-human conversation, children's ability to judge and acquire conversational floor when needed are foundational to their participation in conversation. On the opportunity level, conversational agents that easily offer floor access can support timely intervention from the child. This can be seen from the repair behaviors in our study, where children actively repaired many turn-taking breakdowns by standing their ground on what they intend to speak when they can quickly regain the floor access from the CA. However, unconditional floor access upon any speech input might hinder the CA's successful contribution, leading to unproductive conversation and ineffective design. For instance, children might engage in gaming-the-system behavior and intentionally interrupt the agent's conversation without making proper use of the opportunity. Thus, \textit{conversational agent's turn-taking management needs to go beyond the acoustic cues of the child, and to also consider the conversational contexts to give \textbf{meaningful turn-taking opportunities} to the child.} 

On the capacity to engage in fluent turn-taking, previous research in developmental science suggests that children's conversational turn-taking is a gradual developmental process, involving the several cognitive developments for language encoding, planning, and speech production \citep{levinsonTurntakingHumanCommunication2016, nguyenSystematicReviewBayesian2022a}. Further, some theory suggest that their turn-taking is influenced by their conversational partner \citep{wilson2005oscillator}. Based on those findings, designing conversational agents to support children's turn-taking capacities needs to adjust to the child's behaviors (i.e., waiting for the child's response) to allocate enough temporal resource for the child to prepare their responses. Children's responsive behaviors (e.g., request for time, non-aligned answers), as we have seen, serves as a good indicator of their temporal and cognitive demands. \textit{A conversational agent should contextually consider the difficulty of the preceding dialog and children's responsive patterns, and adjust its behaviors (e.g., persistent follow-ups) to \textbf{avoid excessive temporal and cognitive demands} on children's turn-taking}. Conversational agents could also consider children's prior interactions and response patterns to adapt conversational features, effectively personalizing conversational mechanics for children's varying dialogical needs.

\subsubsection{Supporting Children's Agency on To Whom to Speak} To whom to speak is restricted by the participation-shift constraint where the preceding speaker's direct addressee is more likely to uptake the conversation. This has two implications on one's participation: (a) when one is addressed but wishes not to speak, (b) when one wishes to contribute but someone else is addressed. In dyadic CAI, the addressee of the agent's turn-taking is always the child. \textit{Conversational agent in dyadic interaction should \textbf{provide opportunity or options for the child to relinquish or exit the conversation} with an explicit widget or conversational mechanics.} In our educational case study, we provided both the conversational mechanism (i.e., the child can verbally express intent to end the conversation, e.g., ``let's go back to the storybook") as well as a visual widget (i.e., close button on the tablet). The dual implementation is because we found that the conversational agent's intent recognition might not be accurate or might not always have an immediate effect. While promoting engaging conversational interaction is an important aspect of children's experience, intuitive and effective exit options are necessary for supporting children's agency. 

Children might have different capabilities to exercise conversational exits when being addressed by the agent. According to the participant-shift constraint, children might feel obligated to uptake when the agent's request is targeted towards them. However, we did observe a few cases of children's interaction refusal, where they explicitly refused to respond to the agent's turn. It is worth noting that those refusal behaviors are not sanctioning behaviors triggered by inappropriate or out-of-the-line speech from the agent; rather, they are often late-stage in multi-turn conversations and children were ready to move on from it (e.g., ``can we go back to reading?''). Such refusal is also a type of conversational agency that children exercise and introduces an opportunity for the agent to preserve this agency by winding down the conversation.  \textit{In addition to providing opportunities for the child to exit the conversation in multi-turn exchange, conversational agents should detect early signs of response fatigue and \textbf{avoid excessive turn-taking with children who are less comfortable refusing uptaking} from the agent.}

\subsubsection{Supporting Children's Agency on What to Say} The relevance constraint limits what can be spoken at each conversational turn, consequentially, when certain things can be said in the course of development. In the context of educational conversations, enforcing topical relevance and the agent's scaffolding strategies might have pedagogical and safety implications, yet, it might also limit children's opportunity to change the topic, lead the conversation, and engage in active learning. In our study, children's responsive role might be an expected result of the agent's proactive scaffolding of storybook questions. Referring to parent-child interaction, prior longitudinal observational study shows that children as early as 4 to 5 years old frequently ask a variety of spontaneous questions in adult-guided reading sessions, many of which are about story/word meaning \citep{yadenPreschoolersQuestionsPictures1989} and shift towards causal questions (i.e., ``why'' and ``how'') as they get older. \textit{Conversational agent design should enable \textbf{more opportunities for children to initiate, lead, and change the conversational topic}, balancing the support of their curious inquiries with pedagogical frameworks in conversation scaffolding.} One challenge when relaxing the constraint is to identify the relevant curiosity from another direction that might be counterproductive or inappropriate. 

Additionally, we observe that children have different capabilities to proactively participate in the discussion, and the way they inquire might suggest individual differences of interests and levels of meta-cognitive development. While in some cases, children redirect the conversation out of their curiosity of the agent, some children use questions for their active learning and question answering. In the case of P11, instead of responding to the CA's scaffolding question, the child proposed a question they had about the content (``Actually, I have a question.'') 
\textit{Beyond offering children opportunities for proactive participation in conversation, conversational agents should 
\textbf{employ explicit interventions or design strategies to support children's meta-cognitive skill} relevant to conversational interaction.}

\subsubsection{Supporting Children's Agency in the Face of Failed Expectancy} The affordance of conversational agents directly influence children's experience of what are permissible behaviors. Our analysis showed that children's repair attempts are often not supported by the agent. For instance, when P11 requested for more time, the agent acknowledged the child's request while continued probing without actually providing what they needed. Previous work has shown that the ratio of repair in child-agent communication is much lower than in child-adult conversation \citep{liSaidKnightNot2024}, indicating that children need further scaffolding to be able to engage in repair behavior. In addition to the ontological difference, children's lower repair attempt might also be attributed to the agent's non-cooperativeness. In addition to effort on breakdown detection and prevention of communication breakdowns, it is also important for \textit{conversational agents to \textbf{actively support children's need with actualized behaviors} rather than empty words.}

Additionally, not all children are fluent at repairing a communication breakdown. In our study, we observe that children do not always engage in repair behaviors when needed. In some cases, they might not recognize when a breakdown happens or know how to repair from it. In some other cases, this could indicate that the agent does not recognize conversational breakdown in a timely manner and afford children the time and floor to repair it (e.g., give the child opportunity to correct a misunderstanding). For instance, when an agent misunderstood or failed to capture the child's intended meaning, it can be opaque for the child to notice, or in some case, it might be too strenuous to repair. In the case of P05, the agent acknowledged the child's repair during a misunderstanding, yet introduced another misunderstanding by jumping to a second guess. This led the child to accommodate for the agent's second guess instead of attempting to repair again. In those cases, the \textit{conversational agent needs to be \textbf{proactive on detecting communication breakdowns} by checking the contextual relevance of what it believes the child conveyed, and upon some certainty, it should \textbf{tentatively initiate or facilitate repair without presumptions}}.

\subsubsection{Children's Capability to Enact in Long-form Conversational Interaction towards Intended Goals} So far, we focused on CA designing guidelines to support children's agency by providing \textit{opportunity} and considering \textit{children's (varying) capability} in different facets of conversational agency. Children's \textit{capability to enact} in \citeauthor{brodAgencyDoesNot2026}'s model focuses on children's metacognitive control to monitor and adjust behavior toward a long-term goal, and their volitional control to persist in the face of distractions \citep{brodAgencyDoesNot2026}. Given the dialogic reading context of our study, our exploration of colloquial agency is limited by the expressiveness of children's ``goal''. However, considering children's meta-cognitive abilities becomes important when designing for other conversational activities where children's colloquial agency is more expressive. For instance, many recent AI-supported co-creativity work considers conversational agents (e.g., story co-creation \citep{aliInclusiveCoCreativeChildRobot2025, han2025empowering, vaithilingamImaginingFutureDesigning2024, linCreativeWandSystem2022a}). In those contexts, conversational interaction becomes a vehicle through which the child \textit{negotiates} what they intend to do with what the agent can do or have done, and their \textit{creative outcomes} can be viewed as a result of their colloquial agency. Due to the limitations of our study context, we refrain from proposing guidelines around children's self-regulatory and volitional capabilities. Future work should examine how to design conversational agents to support children's exercise of technical agency with AI conversational agents in activities that involve pursuing long-term goals, and how their individual differences in metacognitive and volitional control might affect their goal attainment. This is particularly relevant when the conversational agent might influence the child's choices. For instance, in \citep{han2025empowering}'s study, a child reported that the AI persistently steered the story's development toward a particular plot, disregarding their intended direction. In those cases, children's metacognitive control in monitoring and tracking their intended goal is important to ensure they do not easily conform to the AI's suggestions. Their volitional control to persist in their goal might change how much of the final outcome reflects their colloquial agency, rather than the agent's input. Conversational agents should be designed to account for children's differences in these respects, to prevent hindering children's volitional and self-regulatory capacities.

\subsection{Implication of Conversational Agency and Cognitive Development}
According to Vygotsky's sociocultural theory, children's higher psychological functions develop through social interactions before being gradually internalized. Children's social speech—their use of language to communicate intentions, coordinate activities, and negotiate meaning with others—provides an important foundation for the development of inner speech and self-regulatory processes. From this perspective, conversation is not merely a medium for language acquisition but also a developmental context in which children learn to articulate thoughts, navigate different perspectives, and construct shared understanding. While conversational technologies are often designed to support children's language development, an emphasis on discrete learning outcomes, such as vocabulary acquisition or linguistic accuracy, may overlook other developmentally meaningful processes that unfold through conversation.

This consideration is particularly relevant to socially interactive conversational agents, given evidence of children's social engagement with voice assistants and social robots. Understanding the developmental implications of these technologies requires consideration of not only what children learn, but also how they participate in the interactions through which learning may occur. Evaluations that focus on children's behaviors in isolation may overlook how these behaviors are enabled or constrained by the agent's actions. Conversely, evaluations centered on the quality of AI-generated behaviors, such as their accuracy or appropriateness, may overlook how children respond to these behaviors and how the interaction subsequently unfolds. Neither perspective alone fully captures the reciprocal dynamics of child–agent interaction that may be developmentally meaningful.

Our study draws on interaction analysis to examine how children's conversational behaviors are situated within the unfolding dynamics of dyadic child–robot interaction. Through the lens of conversational agency, we examine how the robot's behaviors afford or constrain children's opportunities to actively participate in and shape conversations. Although our analysis does not establish the long-term developmental consequences of these interactional dynamics, it provides an example of how developmentally relevant processes can be investigated at the interactional level. We advocate for greater engagement with interaction analysis in longitudinal child–AI research to better understand how repeated interactions with conversational agents may support or constrain children's developing capabilities.

\section{Conclusion}
As conversational agents (CAs) are increasingly designed to support children's learning, our understanding of the interactional processes through which these agents might influence children's behavior and cognitive development remains limited. While previous empirical studies have often emphasized children's individual behavioral and learning outcomes, such evaluations may overlook the interactional dynamics that unfold in multi-turn conversations. Without understanding these dynamics, important aspects of children's conversational experiences, as well as opportunities for designing agents that support their needs, may remain overlooked. In this work, we draw upon \citeauthor{gibsonSeizingMomentProblem2000}'s theory of conversational agency as a conceptual model to examine the constraints surrounding fundamental aspects of children's conversational participation: \textit{when} to speak, \textit{what} to say, and \textit{what} they can expect from their conversational partner. To demonstrate the analytical utility of this conceptual model, we operationalize it using methods from conversation analysis and investigate the interactional dynamics in a real-world corpus of child-robot multi-turn conversations. Our analysis reveals how children's conversational agency might be constrained through recurring interactional dynamics imposed by the agent, including \textit{the shaping children's participation roles}, \textit{frictions in meaningful and effective turn-taking}, and \textit{the vulnerability of conversational uptake masked by the agent's performative cooperation}. Drawing on these analytical insights, we further contribute design guidelines for developing agency-supportive conversational agents.

Nevertheless, our analysis remains exploratory. First, our analysis draws upon a relatively small conversational corpus situated within a particular educational context. How conversational agency manifests, and which aspects of agency are particularly salient, may vary across conversational contexts, such as goal-directed versus open-ended conversations. Secondly, our work primarily focuses on \textit{technical agency}, with limited examination of \textit{colloquial agency}. As discussed above in our design recommendations, future research should investigate the relationship between children's \textit{technical} and \textit{colloquial agency}, particularly in conversational activities that accommodate more diverse, self-directed, and expressive goals/objectives. Finally, our current work considered agency primarily through analytical interpretation of observable conversational behaviors, without directly capturing children's perceptions of their own conversational experiences. Understanding children's perceived agency is particularly important given that similar conversational behaviors may reflect different subjective experiences. For instance, withdrawal from a conversation (e.g., refusal) may constitute an intentional exercise of agency for one child, while reflecting another child's difficulty in accessing the conversational floor. Developing and validating age-appropriate instruments for assessing perceived conversational agency remains a challenging yet essential research endeavor. We see the integration of interactional analysis and children's subjective experiences as an important step towards a more comprehensive understanding of conversational agency, and, ultimately, towards designing sustained interactions with CAs that supports children's developing abilities. 

\section{Limitations}
While this study seeks to empirically ground the conceptualization of conversational agency in a real-world child–robot conversational dataset, several limitations warrant consideration. First, the in-the-wild study was interrupted due to geopolitical events, resulting in a shorter deployment than originally planned. Although the collected data still span multiple interaction sessions, the limited duration precludes a systematic examination of how children's conversational behaviors and experiences of agency evolve over time. Future longitudinal studies could investigate how children's conversational agency develops through sustained interactions with a robot. Second, as an exploratory study, our primary objective was to capture and analyze naturalistic, multi-turn child–robot dialogues rather than to systematically compare different conversational agent designs. Consequently, our findings provide limited insight into how specific robot design choices influence children's conversational agency. We envision the proposed conceptual model and empirical findings as a foundation for future comparative studies to systematically explore the design space of agency-supportive conversational child–robot interactions. Lastly, we employed multiple qualitative approaches to conversational analysis to operationalize the conceptual model of conversational agency through observable behavioral indicators. Although multiple raters were involved and inter-rater reliability (IRR) was assessed, reliability assessments were conducted on subsets of the dataset. Future work could further refine and validate these behavioral coding schemes across raters, populations, and interaction contexts. Furthermore, while observable conversational behaviors provide empirical indicators of how children exercise agency within an interaction, they do not necessarily capture children's subjective experiences of conversational agency. The absence of certain agentic behaviors, for instance, may reflect individual preferences rather than perceived constraints. Future work should further examine the relationship between children's behavioral expressions and subjective experiences of conversational agency.



\bibliographystyle{ACM-Reference-Format}
\bibliography{my-ref}

@article{rudenkoChildFactorChild2024,
  title = {The {{Child Factor}} in {{Child}}–{{Robot Interaction}}: {{Discovering}} the {{Impact}} of {{Developmental Stage}} and {{Individual Characteristics}}},
  shorttitle = {The {{Child Factor}} in {{Child}}–{{Robot Interaction}}},
  author = {Rudenko, Irina and Rudenko, Andrey and Lilienthal, Achim J. and Arras, Kai O. and Bruno, Barbara},
  date = {2024-08},
  year = {2024},
  journaltitle = {International Journal of Social Robotics},
  shortjournal = {Int J of Soc Robotics},
  volume = {16},
  number = {8},
  pages = {1879--1900},
  issn = {1875-4791, 1875-4805},
  doi = {10.1007/s12369-024-01121-5},
  langid = {english}
}

@article{rohlfingSocialDialogicalRoles2022,
  title = {Social/Dialogical Roles of Social Robots in Supporting Children’s Learning of Language and Literacy—{{A}} Review and Analysis of Innovative Roles},
  author = {Rohlfing, Katharina J. and Altvater-Mackensen, Nicole and Caruana, Nathan and Van Den Berghe, Rianne and Bruno, Barbara and Tolksdorf, Nils F. and Hanulíková, Adriana},
  date = {2022-10-05},
  year = {2022},
  journaltitle = {Frontiers in Robotics and AI},
  shortjournal = {Front. Robot. AI},
  volume = {9},
  pages = {971749},
  issn = {2296-9144},
  doi = {10.3389/frobt.2022.971749},
  langid = {english}
}

@article{chenSocialRobotsConversational2025,
  title = {Social Robots as Conversational Catalysts: {{Enhancing}} Long-Term Human-Human Interaction at Home},
  shorttitle = {Social Robots as Conversational Catalysts},
  author = {Chen, Huili and Kim, Yubin and Patterson, Kejia and Breazeal, Cynthia and Park, Hae Won},
  year = 2025,
  month = mar,
  journal = {Science Robotics},
  volume = {10},
  number = {100},
  pages = {eadk3307},
  issn = {2470-9476},
  doi = {10.1126/scirobotics.adk3307},
  langid = {english}
}

@inproceedings{zhang2023social,
  title={A social robot reading partner for explorative guidance},
  author={Zhang, Xiajie and Breazeal, Cynthia and Park, Hae Won},
  booktitle={proceedings of the 2023 ACM/IEEE international conference on human-robot interaction},
  pages={341--349},
  year={2023}
}

@article{nguyenSystematicReviewBayesian2022a,
  title = {A Systematic Review and {{Bayesian}} Meta-Analysis of the Development of Turn Taking in Adult–Child Vocal Interactions},
  author = {Nguyen, Vivian and Versyp, Otto and Cox, Christopher and Fusaroli, Riccardo},
  date = {2022-07-01},
  year = {2022},
  journaltitle = {Child Development},
  volume = {93},
  number = {4},
  pages = {1181--1200},
  issn = {0009-3920, 1467-8624},
  doi = {10.1111/cdev.13754},
  langid = {english}
}

@article{levinsonTurntakingHumanCommunication2016,
  title = {Turn-Taking in {{Human Communication}} – {{Origins}} and {{Implications}} for {{Language Processing}}},
  author = {Levinson, Stephen C.},
  date = {2016-01},
  year = {2016},
  journaltitle = {Trends in Cognitive Sciences},
  shortjournal = {Trends in Cognitive Sciences},
  volume = {20},
  number = {1},
  pages = {6--14},
  issn = {13646613},
  doi = {10.1016/j.tics.2015.10.010},
  langid = {english}
}

@inproceedings{malnatskyRobotBookwormFostering2026,
  title = {The {{Robot Bookworm}}: {{Fostering Children}}'s {{Reading Motivation}} through {{Personalized Book Discussions}}},
  shorttitle = {The {{Robot Bookworm}}},
  booktitle = {Proceedings of the 21st {{ACM}}/{{IEEE International Conference}} on {{Human-Robot Interaction}}},
  author = {Malnatsky, Elena and Ul Husan, Sobhaan and Sinha, Kuhu and Veld, Sofie and Van Nee, Rafaella and Wijnhorst, Dani{\"e}l and Wang, Shenghui and Hindriks, Koen and Ligthart, Mike E.U.},
  year = 2026,
  month = mar,
  pages = {1010--1019},
  publisher = {ACM},
  address = {Edinburgh Scotland UK},
  doi = {10.1145/3757279.3785618},
  isbn = {979-8-4007-2128-1},
  langid = {english}
}

@inproceedings{leyzberg2012physical,
  title={The physical presence of a robot tutor increases cognitive learning gains},
  author={Leyzberg, Daniel and Spaulding, Samuel and Toneva, Mariya and Scassellati, Brian},
  booktitle={Proceedings of the annual meeting of the cognitive science society},
  volume={34},
  number={34},
  year={2012}
}

@incollection{kennedyHigherNonverbalImmediacy2015,
  title = {Higher {{Nonverbal Immediacy Leads}} to {{Greater Learning Gains}} in {{Child-Robot Tutoring Interactions}}},
  booktitle = {Social {{Robotics}}},
  author = {Kennedy, James and Baxter, Paul and Senft, Emmanuel and Belpaeme, Tony},
  editor = {Tapus, Adriana and André, Elisabeth and Martin, Jean-Claude and Ferland, François and Ammi, Mehdi},
  date = {2015},
  year = {2015},
  volume = {9388},
  pages = {327--336},
  publisher = {Springer International Publishing},
  location = {Cham},
  doi = {10.1007/978-3-319-25554-5_33},
  isbn = {978-3-319-25553-8 978-3-319-25554-5},
  langid = {english}
}

@article{michaelisReadingSociallyTransforming2018,
  title = {Reading Socially: {{Transforming}} the in-Home Reading Experience with a Learning-Companion Robot},
  shorttitle = {Reading Socially},
  author = {Michaelis, Joseph E. and Mutlu, Bilge},
  date = {2018-08-22},
  journaltitle = {Science Robotics},
  shortjournal = {Sci. Robot.},
  volume = {3},
  number = {21},
  pages = {eaat5999},
  issn = {2470-9476},
  doi = {10.1126/scirobotics.aat5999},
  langid = {english}
}

@article{xuSameBenefitsDifferent2021,
  title = {Same Benefits, Different Communication Patterns: {{Comparing Children}}'s Reading with a Conversational Agent vs. a Human Partner},
  shorttitle = {Same Benefits, Different Communication Patterns},
  author = {Xu, Ying and Wang, Dakuo and Collins, Penelope and Lee, Hyelim and Warschauer, Mark},
  date = {2021-02},
  year = {2021},
  journaltitle = {Computers \& Education},
  shortjournal = {Computers \& Education},
  volume = {161},
  pages = {104059},
  issn = {03601315},
  doi = {10.1016/j.compedu.2020.104059},
  langid = {english}
}

@inproceedings{xu2020exploring,
  title={Exploring young children's engagement in joint reading with a conversational agent},
  author={Xu, Ying and Warschauer, Mark},
  booktitle={Proceedings of the interaction design and children conference},
  pages={216--228},
  year={2020}
}

@inproceedings{liSaidKnightNot2024,
  title = {"{{I Said Knight}}, {{Not Night}}!": {{Children}}'s {{Communication Breakdowns}} and {{Repairs}} with {{AI Versus Human Partners}}},
  shorttitle = {"{{I Said Knight}}, {{Not Night}}!"},
  booktitle = {Proceedings of the 23rd {{Annual ACM Interaction Design}} and {{Children Conference}}},
  author = {Li, Zhixin and Thomas, Trisha and Yu, Chi-Lin and Xu, Ying},
  date = {2024-06-17},
  year = {2024},
  pages = {781--788},
  publisher = {ACM},
  location = {Delft Netherlands},
  doi = {10.1145/3628516.3659394},
  eventtitle = {{{IDC}} '24: {{Interaction Design}} and {{Children}}},
  isbn = {979-8-4007-0442-0},
  langid = {english}
}

@article{chouinardChildrensQuestionsMechanism,
  title = {Children's {{Questions}}: {{A Mechanism}} for {{Cognitive Development}}},
  author = {Chouinard, Michelle M},
  langid = {english},
  year = {2007}
}

@article{harris2011young,
  title={Young children's selective trust in informants},
  author={Harris, Paul L and Corriveau, Kathleen H},
  journal={Philosophical Transactions of the Royal Society B: Biological Sciences},
  volume={366},
  number={1567},
  pages={1179},
  year={2011}
}

@article{gweonSinsOmissionChildren2014,
  title = {Sins of Omission: {{Children}} Selectively Explore When Teachers Are under-Informative},
  shorttitle = {Sins of Omission},
  author = {Gweon, Hyowon and Pelton, Hannah and Konopka, Jaclyn A. and Schulz, Laura E.},
  date = {2014-09},
  year = {2014},
  journaltitle = {Cognition},
  shortjournal = {Cognition},
  volume = {132},
  number = {3},
  pages = {335--341},
  issn = {00100277},
  doi = {10.1016/j.cognition.2014.04.013},
  langid = {english}
}

@article{millsLearningWhoKnows2016,
  title = {Learning {{Who Knows What}}: {{Children Adjust Their Inquiry}} to {{Gather Information}} from {{Others}}},
  shorttitle = {Learning {{Who Knows What}}},
  author = {Mills, Candice M. and Landrum, Asheley R.},
  date = {2016-06-27},
  year = {2016},
  journaltitle = {Frontiers in Psychology},
  shortjournal = {Front. Psychol.},
  volume = {7},
  issn = {1664-1078},
  doi = {10.3389/fpsyg.2016.00951},
  langid = {english}
}

@article{molinaroMultifacetedInformationseekingMotives2023,
  title = {Multifaceted Information-Seeking Motives in Children},
  author = {Molinaro, Gaia and Cogliati Dezza, Irene and Bühler, Sarah Katharina and Moutsiana, Christina and Sharot, Tali},
  date = {2023-09-07},
  year = {2023},
  journaltitle = {Nature Communications},
  shortjournal = {Nat Commun},
  volume = {14},
  number = {1},
  pages = {5505},
  issn = {2041-1723},
  doi = {10.1038/s41467-023-40971-x},
  langid = {english}
}

@incollection{oh2025hey,
  title={" Hey Curio, Can You Tell Me More?": Children's Information-Seeking and Trust in AI},
  author={Oh, Sunhyo and Zhang, Chao and Girouard-Hallam, Lauren and Zhou, Zihao and March, Halie and Jayaramu, Srushti and Xu, Ying},
  booktitle={Proceedings of the 24th Interaction Design and Children},
  pages={545--555},
  year={2025}
}

@article{geng2025living,
  title={Living in a digital ecology: Children's selective trust in technological informants},
  author={Geng, Zuofei and Zeng, Bei and Huang, Jin},
  journal={Journal of Applied Developmental Psychology},
  volume={101},
  pages={101872},
  year={2025},
  publisher={Elsevier}
}

@article{li2024younger,
  title={Younger, not older, children trust an inaccurate human informant more than an inaccurate robot informant},
  author={Li, Xiaoqian and Yow, W Quin},
  journal={Child Development},
  volume={95},
  number={3},
  pages={988--1000},
  year={2024},
  publisher={Oxford University Press}
}

@article{unlutabak2025children,
  title={Children's information search with social robots: A focus on Children's question-asking behavior},
  author={{\"U}nl{\"u}tabak, Burcu and Barkana, Duygun Erol},
  journal={International Journal of Child-Computer Interaction},
  volume={45},
  pages={100751},
  year={2025},
  publisher={Elsevier}
}

@article{baumann2023people,
  title={People do not always know best: preschoolers’ trust in social robots},
  author={Baumann, Anna-Elisabeth and Goldman, Elizabeth J and Meltzer, Alexandra and Poulin-Dubois, Diane},
  journal={Journal of Cognition and Development},
  volume={24},
  number={4},
  pages={535--562},
  year={2023},
  publisher={Taylor \& Francis}
}

@inproceedings{wrightFictionalVsFactual2026,
  title = {Fictional vs. {{Factual Robot Tutor Dialogue Can Shape Child Social-Emotional Learning}}},
  booktitle = {Proceedings of the 21st {{ACM}}/{{IEEE International Conference}} on {{Human-Robot Interaction}}},
  author = {Wright, Lauren L. and Li, Kaitlyn and Watkins, Hewitt and Kim, Kiljoong and Sebo, Sarah},
  date = {2026-03-16},
  year = {2026},
  pages = {524--533},
  publisher = {ACM},
  location = {Edinburgh Scotland UK},
  doi = {10.1145/3757279.3785596},
  eventtitle = {{{HRI}} '26: 21st {{ACM}}/{{IEEE International Conference}} on {{Human-Robot Interaction}}},
  isbn = {979-8-4007-2128-1},
  langid = {english}
}

@article{thinkingmachines2026interactionmodels,
  author = {Thinking Machines Lab TML},
  title = {Interaction Models: A Scalable Approach to Human-AI Collaboration},
  journal = {Thinking Machines Lab: Connectionism},
  year = {2026},
  month = {May},
  note = {https://thinkingmachines.ai/blog/interaction-models/},
  doi = {10.64434/tml.20260511},
}

@inproceedings{voyseyAgencyChildAI2026,
  title = {Agency in {{Child}}–{{AI Interaction}}: {{A Review}} of {{How It Is Conceptualised}}, {{Studied}}, and {{Supported}} in {{HCI}}},
  shorttitle = {Agency in {{Child}}–{{AI Interaction}}},
  booktitle = {Proceedings of the 25th {{Annual ACM Interaction Design}} and {{Children Conference}}},
  author = {Voysey, Isobel and Vizgirda, Vidminas and Turner, Sarah and Dias Duran, Leslye Denisse and Pauzi, Zaki and Mavrikis, Manolis and Prunkl, Carina and Zhao, Jun},
  date = {2026-06-22},
  year = {2026},
  pages = {573--587},
  publisher = {ACM},
  location = {Brighton United Kingdom},
  doi = {10.1145/3773077.3806105},
  eventtitle = {{{IDC}} '26: {{Proceedings}} of the 25th {{Interaction Design}} and {{Children Conference}}},
  isbn = {979-8-4007-2283-7},
  langid = {english}
}

@article{gibsonSeizingMomentProblem2000,
  title = {Seizing the {{Moment}}: {{The Problem}} of {{Conversational Agency}}},
  shorttitle = {Seizing the {{Moment}}},
  author = {Gibson, David R.},
  date = {2000-11},
  year = {2000},
  journaltitle = {Sociological Theory},
  shortjournal = {Sociological Theory},
  volume = {18},
  number = {3},
  pages = {368--382},
  issn = {0735-2751, 1467-9558},
  doi = {10.1111/0735-2751.00106},
  langid = {english}
}

@inproceedings{bennettHowDoesHCI2023,
  title = {How Does {{HCI Understand Human Agency}} and {{Autonomy}}?},
  booktitle = {Proceedings of the 2023 {{CHI Conference}} on {{Human Factors}} in {{Computing Systems}}},
  author = {Bennett, Dan and Metatla, Oussama and Roudaut, Anne and Mekler, Elisa D.},
  date = {2023-04-19},
  pages = {1--18},
  publisher = {ACM},
  location = {Hamburg Germany},
  doi = {10.1145/3544548.3580651},
  eventtitle = {{{CHI}} '23: {{CHI Conference}} on {{Human Factors}} in {{Computing Systems}}},
  isbn = {978-1-4503-9421-5},
  langid = {english}
}

@article{whitehurst1988accelerating,
  title={Accelerating language development through picture book reading.},
  author={Whitehurst, Grover J and Falco, Francine L and Lonigan, Christopher J and Fischel, Janet E and DeBaryshe, Barbara D and Valdez-Menchaca, Marta C and Caulfield, Marie},
  journal={Developmental psychology},
  volume={24},
  number={4},
  pages={552},
  year={1988},
  publisher={American Psychological Association}
}

@article{yadenPreschoolersQuestionsPictures1989,
  title = {Preschoolers' {{Questions}} about {{Pictures}}, {{Print Conventions}}, and {{Story Text}} during {{Reading Aloud}} at {{Home}}},
  author = {Yaden, David B. and Smolkin, Laura B. and Conlon, Alice},
  date = {1989-21},
  year = {1989},
  journaltitle = {Reading Research Quarterly},
  shortjournal = {Reading Research Quarterly},
  volume = {24},
  number = {2},
  eprint = {747864},
  eprinttype = {jstor},
  pages = {188},
  issn = {00340553},
  doi = {10.2307/747864},
  langid = {english}
}

@article{wilson2005oscillator,
  title={An oscillator model of the timing of turn-taking},
  author={Wilson, Margaret and Wilson, Thomas P},
  journal={Psychonomic bulletin \& review},
  volume={12},
  number={6},
  pages={957--968},
  year={2005},
  publisher={Springer}
}

@inproceedings{drugaHeyGoogleIt2017,
  title = {"{{Hey Google}} Is It {{OK}} If {{I}} Eat You?": {{Initial Explorations}} in {{Child-Agent Interaction}}},
  shorttitle = {"{{Hey Google}} Is It {{OK}} If {{I}} Eat You?},
  booktitle = {Proceedings of the 2017 {{Conference}} on {{Interaction Design}} and {{Children}}},
  author = {Druga, Stefania and Williams, Randi and Breazeal, Cynthia and Resnick, Mitchel},
  date = {2017-06-27},
  pages = {595--600},
  publisher = {ACM},
  location = {Stanford California USA},
  doi = {10.1145/3078072.3084330},
  eventtitle = {{{IDC}} '17: {{Interaction Design}} and {{Children}}},
  isbn = {978-1-4503-4921-5},
  langid = {english}
}

@inproceedings{beneteauCommunicationBreakdownsFamilies2019,
  title = {Communication {{Breakdowns Between Families}} and {{Alexa}}},
  booktitle = {Proceedings of the 2019 {{CHI Conference}} on {{Human Factors}} in {{Computing Systems}}},
  author = {Beneteau, Erin and Richards, Olivia K. and Zhang, Mingrui and Kientz, Julie A. and Yip, Jason and Hiniker, Alexis},
  date = {2019-05-02},
  year = {2019},
  pages = {1--13},
  publisher = {ACM},
  location = {Glasgow Scotland Uk},
  doi = {10.1145/3290605.3300473},
  eventtitle = {{{CHI}} '19: {{CHI Conference}} on {{Human Factors}} in {{Computing Systems}}},
  isbn = {978-1-4503-5970-2},
  langid = {english}
}

@online{parreiraCallingBackupHow2026,
  title = {Calling for {{Backup}}: {{How Children Navigate Successive Robot Communication Failures}}},
  shorttitle = {Calling for {{Backup}}},
  author = {Parreira, Maria Teresa and Neto, Isabel and Rocha, Filipa and Ju, Wendy},
  date = {2026-01-02},
  year = {2026},
  eprint = {2601.00754},
  eprinttype = {arXiv},
  eprintclass = {cs.RO},
  doi = {10.48550/arXiv.2601.00754},
  langid = {english},
  pubstate = {prepublished}
}

@inproceedings{valenciaConversationalAgencyAugmentative2020,
  title = {Conversational {{Agency}} in {{Augmentative}} and {{Alternative Communication}}},
  booktitle = {Proceedings of the 2020 {{CHI Conference}} on {{Human Factors}} in {{Computing Systems}}},
  author = {Valencia, Stephanie and Pavel, Amy and Santa Maria, Jared and Yu, Seunga (Gloria) and Bigham, Jeffrey P. and Admoni, Henny},
  date = {2020-04-21},
  pages = {1--12},
  publisher = {ACM},
  location = {Honolulu HI USA},
  doi = {10.1145/3313831.3376376},
  eventtitle = {{{CHI}} '20: {{CHI Conference}} on {{Human Factors}} in {{Computing Systems}}},
  isbn = {978-1-4503-6708-0},
  langid = {english}
}

@article{silvaIncreasingPerceivedAgency2019,
  title = {Increasing {{Perceived Agency}} in {{Human}}‐{{AI Interactions}}: {{Learnings}} from {{Piloting}} a {{Voice User Interface}} with {{Drivers}} on {{Uber}}},
  shorttitle = {Increasing {{Perceived Agency}} in {{Human}}‐{{AI Interactions}}},
  author = {Silva, Jake},
  date = {2019-11},
  journaltitle = {Ethnographic Praxis in Industry Conference Proceedings},
  shortjournal = {Ethnographic Praxis},
  volume = {2019},
  number = {1},
  pages = {441--456},
  issn = {1559-890X, 1559-8918},
  doi = {10.1111/1559-8918.2019.01299},
  langid = {english}
}

@inproceedings{gillet2021robot,
  title={Robot gaze can mediate participation imbalance in groups with different skill levels},
  author={Gillet, Sarah and Cumbal, Ronald and Pereira, Andr{\'e} and Lopes, Jos{\'e} and Engwall, Olov and Leite, Iolanda},
  booktitle={Proceedings of the 2021 ACM/IEEE international conference on human-robot interaction},
  pages={303--311},
  year={2021}
}

@inproceedings{pu2026s,
  title={Who’s the Boss? Children Negotiate Robot Control across Role and Context},
  author={Pu, Isabella and Rogers, Kantwon and Dinh, Linh Dieu and Alghowinem, Sharifa and Breazeal, Cynthia},
  booktitle={Proceedings of the 21st ACM/IEEE International Conference on Human-Robot Interaction},
  pages={395--405},
  year={2026}
}

@article{brink2020robot,
  title={Robot teachers for children? Young children trust robots depending on their perceived accuracy and agency.},
  author={Brink, Kimberly A and Wellman, Henry M},
  journal={Developmental Psychology},
  volume={56},
  number={7},
  pages={1268},
  year={2020},
  publisher={American Psychological Association}
}

@article{vollmerChildrenConformAdults2018,
  title = {Children Conform, Adults Resist: {{A}} Robot Group Induced Peer Pressure on Normative Social Conformity},
  shorttitle = {Children Conform, Adults Resist},
  author = {Vollmer, Anna-Lisa and Read, Robin and Trippas, Dries and Belpaeme, Tony},
  date = {2018-08-22},
  year = {2018},
  journaltitle = {Science Robotics},
  shortjournal = {Sci. Robot.},
  volume = {3},
  number = {21},
  pages = {eaat7111},
  issn = {2470-9476},
  doi = {10.1126/scirobotics.aat7111},
  langid = {english}
}

@inproceedings{aliInclusiveCoCreativeChildRobot2025,
  title = {Towards {{Inclusive Co-Creative Child-Robot Interaction}}: {{Can Social Robots Support Neurodivergent Children}}'s {{Creativity}}?},
  shorttitle = {Towards {{Inclusive Co-Creative Child-Robot Interaction}}},
  booktitle = {2025 20th {{ACM}}/{{IEEE International Conference}} on {{Human-Robot Interaction}} ({{HRI}})},
  author = {Ali, Safinah and Abodayeh, Ayat and Dhuliawala, Zahra and Breazeal, Cynthia and Park, Hae Won},
  date = {2025-03-04},
  year = {2025},
  pages = {321--330},
  publisher = {IEEE},
  location = {Melbourne, Australia},
  doi = {10.1109/HRI61500.2025.10974006},
  eventtitle = {2025 20th {{ACM}}/{{IEEE International Conference}} on {{Human-Robot Interaction}} ({{HRI}})},
  isbn = {979-8-3503-7893-1},
  langid = {english}
}

@article{duranInterannotatorAgreementUsing2022,
  title = {Inter-Annotator {{Agreement Using}} the {{Conversation Analysis Modelling Schema}}, for {{Dialogue}}},
  author = {Duran, Nathan and Battle, Steve and Smith, Jim},
  date = {2022-07-03},
  year = {2022},
  journaltitle = {Communication Methods and Measures},
  shortjournal = {Communication Methods and Measures},
  volume = {16},
  number = {3},
  pages = {182--214},
  issn = {1931-2458, 1931-2466},
  doi = {10.1080/19312458.2021.2020229},
  langid = {english}
}

@misc{vaithilingamImaginingFutureDesigning2024,
  title = {Imagining a {{Future}} of {{Designing}} with {{AI}}: {{Dynamic Grounding}}, {{Constructive Negotiation}}, and {{Sustainable Motivation}}},
  shorttitle = {Imagining a {{Future}} of {{Designing}} with {{AI}}},
  author = {Vaithilingam, Priyan and Arawjo, Ian and Glassman, Elena L.},
  year = {2024},
  number = {arXiv:2402.07342},
  eprint = {2402.07342},
  primaryclass = {cs},
  publisher = {arXiv},
  doi = {10.48550/arXiv.2402.07342},
  archiveprefix = {arXiv},
  langid = {english}
}

@online{linCreativeWandSystem2022a,
  title = {Creative {{Wand}}: {{A System}} to {{Study Effects}} of {{Communications}} in {{Co-Creative Settings}}},
  shorttitle = {Creative {{Wand}}},
  author = {Lin, Zhiyu and Agarwal, Rohan and Riedl, Mark},
  date = {2022-08-04},
  year = {2022},
  eprint = {2208.02886},
  eprinttype = {arXiv},
  eprintclass = {cs},
  doi = {10.48550/arXiv.2208.02886},
  langid = {english},
  pubstate = {prepublished}
}

@article{thomazTurnTakingBased2011,
  title = {Turn {{Taking Based}} on {{Information Flow}} for {{Fluent Human}}‐{{Robot Interaction}}},
  author = {Thomaz, Andrea L. and Chao, Crystal},
  date = {2011-12},
  year = {2011},
  journaltitle = {AI Magazine},
  shortjournal = {AI Magazine},
  volume = {32},
  number = {4},
  pages = {53--63},
  issn = {0738-4602, 2371-9621},
  doi = {10.1609/aimag.v32i4.2379},
  langid = {english}
}

@techreport{unicef2025guidance,
  institution = {{UNICEF}},
  author      = {{UNICEF}},
  title       = {Guidance on AI and Children},
  edition     = {3.0},
  year        = {2025}
}

@techreport{UNCRC2021,
  title     = {General comment No. 25 (2021) on children's rights in relation to the digital environment},
  author    = {{UN Committee on the Rights of the Child}},
  institution    = {{United Nations}},
  year      = {2021}
}

@article{kurianDesigningChildSafeConversational2025,
  title = {Designing {{Child-Safe Conversational AI}}: {{Three Dilemmas}} for {{Responsible Design}}},
  author = {Kurian, Nomisha},
  date = {2025},
  langid = {english}
}

@article{kurianDevelopmentallyAlignedAI2025,
  title = {Developmentally Aligned {{AI}}: A Framework for Translating the Science of Child Development into {{AI}} Design},
  shorttitle = {Developmentally Aligned {{AI}}},
  author = {Kurian, Nomisha},
  date = {2025-08-06},
  journaltitle = {AI, Brain and Child},
  shortjournal = {AI Brain Child},
  volume = {1},
  number = {1},
  pages = {9},
  issn = {3059-3883},
  doi = {10.1007/s44436-025-00009-z},
  langid = {english}
}

@inproceedings{wangInformingAgeAppropriateAI2022,
  title = {Informing {{Age-Appropriate AI}}: {{Examining Principles}} and {{Practices}} of {{AI}} for {{Children}}},
  shorttitle = {Informing {{Age-Appropriate AI}}},
  booktitle = {{{CHI Conference}} on {{Human Factors}} in {{Computing Systems}}},
  author = {Wang, Ge and Zhao, Jun and Van Kleek, Max and Shadbolt, Nigel},
  date = {2022-04-29},
  pages = {1--29},
  publisher = {ACM},
  location = {New Orleans LA USA},
  doi = {10.1145/3491102.3502057},
  eventtitle = {{{CHI}} '22: {{CHI Conference}} on {{Human Factors}} in {{Computing Systems}}},
  isbn = {978-1-4503-9157-3},
  langid = {english}
}

@inproceedings{ayobiConversationalAITaking2026,
  title = {Is {{Conversational AI Taking Control}}?: {{From Individualistic}} to {{Holistic Approaches}} to {{Sustaining Human Agency}}},
  shorttitle = {Is {{Conversational AI Taking Control}}?},
  booktitle = {Proceedings of the 8th {{ACM Conference}} on {{Conversational User Interfaces}}},
  author = {Ayobi, Amid and Searle, Benjamin Lucas and Aadan, Khalid and Du, Qiuxin and Bi, Tao},
  date = {2026-07-21},
  pages = {1--5},
  publisher = {ACM},
  location = {Bremen Germany},
  doi = {10.1145/3816046.3816311},
  eventtitle = {{{CUI}} '26: {{ACM Conversational User Interfaces}} 2026},
  isbn = {979-8-4007-2741-2},
  langid = {english}
}

@inproceedings{wuInterfaceRelocatingHuman2026,
  title = {After the {{Interface}}: {{Relocating Human Agency}} in the {{Age}} of {{Conversational AI}}},
  shorttitle = {After the {{Interface}}},
  booktitle = {Proceedings of the 8th {{ACM Conference}} on {{Conversational User Interfaces}}},
  author = {Wu, Mengke and Yao, Mike},
  date = {2026-07-21},
  pages = {1--7},
  publisher = {ACM},
  location = {Bremen Germany},
  doi = {10.1145/3816046.3816301},
  eventtitle = {{{CUI}} '26: {{ACM Conversational User Interfaces}} 2026},
  isbn = {979-8-4007-2741-2},
  langid = {english}
}

@incollection{babai2025navigating,
  title={Navigating the Future of Data-Driven Systems: Children’s perspectives on data and agency},
  author={Babai, Najme and Gazulla, Eva Durall and Iivari, Netta and Kinnula, Marianne},
  booktitle={Proceedings of the 24th Interaction Design and Children},
  pages={124--139},
  year={2025}
}

@inproceedings{toivonen2022interacting,
  title={Interacting by drawing: Introducing machine learning ideas to children at a K--9 science fair},
  author={Toivonen, Tapani and Jormanainen, Ilkka and Tedre, Matti and Mariescu-Istodor, Radu and Valtonen, Teemu and Vartiainen, Henriikka and Kahila, Juho},
  booktitle={CHI conference on human factors in computing systems extended abstracts},
  pages={1--5},
  year={2022}
}

@inproceedings{hubbard2021voice,
  title={Voice design to support young children’s agency in child-agent interaction},
  author={Hubbard, Layne and Ding, Shanli and Le, Vananh and Kim, Pilyoung and Yeh, Tom},
  booktitle={Proceedings of the 3rd Conference on Conversational User Interfaces},
  pages={1--10},
  year={2021}
}

@inproceedings{atabey2025fairness,
  title={Fairness by design: Cross-cultural perspectives from children on AI and fair data processing in their education futures},
  author={Atabey, Ay{\c{c}}a and Wilson, Cara and Urquhart, Lachlan D and Schafer, Burkhard},
  booktitle={Proceedings of the 2025 CHI Conference on Human Factors in Computing Systems},
  pages={1--20},
  year={2025}
}

@article{brodAgencyDoesNot2026,
  title = {Agency Does Not Equal Choice – Conceptualizing Agency for Learning in the Age of {{AI}}},
  author = {Brod, Garvin},
  date = {2026-01},
  journaltitle = {Learning and Individual Differences},
  shortjournal = {Learning and Individual Differences},
  volume = {125},
  pages = {102841},
  issn = {10416080},
  doi = {10.1016/j.lindif.2025.102841},
  langid = {english}
}

@article{bandura2006toward,
  title={Toward a psychology of human agency},
  author={Bandura, Albert},
  journal={Perspectives on psychological science},
  volume={1},
  number={2},
  pages={164--180},
  year={2006},
  publisher={SAGE Publications Sage CA: Los Angeles, CA}
}

@article{emirbayer1998agency,
  title={What is agency?},
  author={Emirbayer, Mustafa and Mische, Ann},
  journal={American journal of sociology},
  volume={103},
  number={4},
  pages={962--1023},
  year={1998},
  publisher={The University of Chicago Press}
}

@misc{Jibo2017,
  author       = {{Jibo, Inc.}},
  title        = {Jibo: The Social Robot for the Home},
  year         = {2017}
}

@inproceedings{park2024jibo,
  title={Jibo community social robot research platform@ scale},
  author={Park, Hae Won and Breazeal, Cynthia and Alghowinem, Sharifa and Ostrowski, Anastasia K and Ferguson, Jon and Zhang, Xiajie and Lee, Dong Won},
  booktitle={Companion of the 2024 ACM/IEEE International Conference on Human-Robot Interaction},
  pages={1346--1348},
  year={2024}
}

@inproceedings{ramnauthGazeBehaviorLongTerm2025,
  title = {Gaze {{Behavior During}} a {{Long-Term}}, {{In-Home}}, {{Social Robot Intervention}} for {{Children}} with {{ASD}}},
  booktitle = {2025 20th {{ACM}}/{{IEEE International Conference}} on {{Human-Robot Interaction}} ({{HRI}})},
  author = {Ramnauth, Rebecca and Shic, Frederick and Scassellati, Brian},
  date = {2025-03-04},
  year = {2025},
  eprint = {2501.02583},
  eprinttype = {arXiv},
  eprintclass = {cs},
  pages = {949--957},
  doi = {10.1109/HRI61500.2025.10973892},
  langid = {english}
}

@article{scassellati2018improving,
  title={Improving social skills in children with ASD using a long-term, in-home social robot},
  author={Scassellati, Brian and Boccanfuso, Laura and Huang, Chien-Ming and Mademtzi, Marilena and Qin, Meiying and Salomons, Nicole and Ventola, Pamela and Shic, Frederick},
  journal={Science Robotics},
  volume={3},
  number={21},
  pages={eaat7544},
  year={2018},
  publisher={American Association for the Advancement of Science}
}

@article{shankar2024jibo,
  title={The JIBO Kids Corpus: A speech dataset of child-robot interactions in a classroom environment},
  author={Shankar, Natarajan Balaji and Afshan, Amber and Johnson, Alexander and Mahapatra, Aurosweta and Martin, Alejandra and Ni, Haolun and Park, Hae Won and Perez, Marlen Quintero and Yeung, Gary and Bailey, Alison and others},
  journal={JASA Express Letters},
  volume={4},
  number={11},
  year={2024},
  publisher={AIP Publishing}
}

@misc{revtranscript2026,
  author = {Rev},
  year = {2026}, 
  title        = {{Rev human transcription service}},
  url          = {https://www.rev.com}
}

@article{mchugh2012interrater,
  title={Interrater reliability: the kappa statistic},
  author={McHugh, Mary L},
  journal={Biochemia medica},
  volume={22},
  number={3},
  pages={276--282},
  year={2012}
}

@article{han2025empowering,
  title={Empowering children’s AI literacy through co-creating stories with LLM},
  author={Han, Ariel and Han, Shenshen},
  booktitle={Proceedings of the 24th Interaction Design and Children},
  pages={994--999},
  year={2025}
}

@article{ashvin2024evaluation,
  title={Evaluation of Speech Foundation Models for ASR on Child-Adult Conversations in Autism Diagnostic Sessions},
  author={Ashvin, Aditya and Lahiri, Rimita and Kommineni, Aditya and Bishop, Somer and Lord, Catherine and Kadiri, Sudarsana Reddy and Narayanan, Shrikanth},
  journal={arXiv preprint arXiv:2409.16135},
  year={2024}
}

@article{tanaka2012children,
  title={Children teach a care-receiving robot to promote their learning: Field experiments in a classroom for vocabulary learning},
  author={Tanaka, Fumihide and Matsuzoe, Shizuko},
  journal={Journal of Human-Robot Interaction},
  volume={1},
  number={1},
  pages={78--95},
  year={2012},
  publisher={Journal of Human-Robot Interaction Steering Committee}
}

@incollection{he2025storypal,
  title={StoryPal: Supporting Young Children's Dialogic Reading with Large Language Models},
  author={He, Kunlei and Gast{\'o}n-Panthaki, Aria and Zhuo, Dongni and Munsey, Joshua and Zhang, Maggie and Warschauer, Mark},
  booktitle={Proceedings of the 24th Interaction Design and Children},
  pages={494--511},
  year={2025}
}

@article{xu2022dialogue,
  title={Dialogue with a conversational agent promotes children’s story comprehension via enhancing engagement},
  author={Xu, Ying and Aubele, Joseph and Vigil, Valery and Bustamante, Andres S and Kim, Young-Suk and Warschauer, Mark},
  journal={Child Development},
  volume={93},
  number={2},
  pages={e149--e167},
  year={2022},
  publisher={Oxford University Press}
}

@article{elo2008qualitative,
  title={The qualitative content analysis process},
  author={Elo, Satu and Kyng{\"a}s, Helvi},
  journal={Journal of advanced nursing},
  volume={62},
  number={1},
  pages={107--115},
  year={2008},
  publisher={Wiley Online Library}
}

@misc{childsafetyai2026,
  title        = {NeurIPS 2026 Workshop on Child Safety in AI},
  author       = {Muhamed, Aashiq and Portnoff, Rebecca S. and Smith, Virginia and Strait, Andrew and Suriyakumar, Vinith and Wilson, Ashia and Wilson, Campbell},
  year         = {2026},
  month        = {December},
  howpublished = {Workshop at the 40th Conference on Neural Information Processing Systems (NeurIPS 2026), Atlanta, GA},
  url          = {https://childsafety-ai.github.io/}
}

@techreport{UNPanelAI2026Children,
  author       = {{UN Independent International Scientific Panel on AI}},
  title        = {The Impact of AI on Children's Rights and Safety},
  institution  = {United Nations},
  type         = {Thematic Brief},
  year         = {2026},
  month        = {December},
  url          = {https://un.org},
  urldate      = {2026-12-23}
}

@misc{bbc_ai_toys_2026,
  author       = {{BBC News}},
  title        = {AI toys for young children need tighter rules, researchers warn},
  year         = {2026},
  month        = {March},
  day          = {13},
  howpublished = {\url{https://bbc.com}},
  note         = {Accessed: 2026-12-23}
}

@misc{openai2026gptrealtime,
  author       = {{OpenAI}},
  title        = {{GPT-Realtime-2.1}: Speech-to-Speech Realtime API Model},
  year         = {2026},
  howpublished = {\url{https://developers.openai.com/api/docs/models/gpt-realtime-2.1}},
  note         = {Model version: gpt-realtime-2.1 (2026-07-07)}
}

@inproceedings{garg2022last,
  title={The last decade of HCI research on children and voice-based conversational agents},
  author={Garg, Radhika and Cui, Hua and Seligson, Spencer and Zhang, Bo and Porcheron, Martin and Clark, Leigh and Cowan, Benjamin R and Beneteau, Erin},
  booktitle={Proceedings of the 2022 CHI conference on human factors in computing systems},
  pages={1--19},
  year={2022}
}

@book{vygotsky1978,
  author    = {Vygotsky, Lev S.},
  title     = {Mind in Society: The Development of Higher Psychological Processes},
  year      = {1978},
  publisher = {Harvard University Press},
  address   = {Cambridge, MA}
}

@article{cassell2000designing,
  title={Designing embodied conversational agents},
  author={Cassell, Justine and Bickmore, Timothy and Campbell, Lee and Vilhjalmsson, Hannes and Yan, Hao},
  journal={Embodied conversational agents},
  pages={29--63},
  year={2000},
  publisher={MIT press, Cambridge}
}

@inproceedings{mutluNonverbalLeakageRobots2009,
  title = {Nonverbal Leakage in Robots: Communication of Intentions through Seemingly Unintentional Behavior},
  shorttitle = {Nonverbal Leakage in Robots},
  booktitle = {Proceedings of the 4th {{ACM}}/{{IEEE}} International Conference on {{Human}} Robot Interaction},
  author = {Mutlu, Bilge and Yamaoka, Fumitaka and Kanda, Takayuki and Ishiguro, Hiroshi and Hagita, Norihiro},
  date = {2009-03-09},
  pages = {69--76},
  publisher = {ACM},
  location = {La Jolla California USA},
  doi = {10.1145/1514095.1514110},
  eventtitle = {{{HRI09}}: {{International Conference}} on {{Human Robot Interaction}}},
  isbn = {978-1-60558-404-1},
  langid = {english}
}

@online{skantzeApplyingGeneralTurntaking2025,
  title = {Applying {{General Turn}}-Taking {{Models}} to {{Conversational Human-Robot Interaction}}},
  author = {Skantze, Gabriel and Irfan, Bahar},
  date = {2025-01-15},
  eprint = {2501.08946},
  eprinttype = {arXiv},
  eprintclass = {cs},
  doi = {10.48550/arXiv.2501.08946},
  langid = {english},
  pubstate = {prepublished}
}

\pagebreak
\onecolumn
\appendix
\section{Codebooks}
\subsection{Conversational Analysis Modeling Schema (CAMS) Codebook}
\label{app:cams_codebook}

\begin{longtable}{
    >{\raggedright\arraybackslash}p{0.24\textwidth}
    >{\raggedright\arraybackslash}p{0.70\textwidth}
}
\caption{The Dialogue Act Definition from CAMS \citep{duranInterannotatorAgreementUsing2022}}
\label{tab:dialogue_act_definitions}\\

\toprule
\textbf{Dialogue Act} & \textbf{Formal Definition} \\
\midrule
\endfirsthead

\multicolumn{2}{c}{\tablename\ \thetable{} -- continued from previous page} \\
\toprule
\textbf{Dialogue Act} & \textbf{Formal Definition} \\
\midrule
\endhead

\midrule
\multicolumn{2}{r}{Continued on next page} \\
\endfoot

\bottomrule
\endlastfoot

propositionalQuestion &
A communicative function performed by the sender, S, in order to know whether the proposition forming the semantic content is true. S assumes that the addressee, A, knows whether the proposition is true or not and puts pressure on A to provide this information. \\

setQuestion &
A communicative function performed by S in order to know which elements of a given set have a certain property specified by the semantic content. S puts pressure on A to provide this information, which S assumes A possesses. S believes that at least one element of the set has that property. \\

choiceQuestion &
A communicative function performed by S in order to know which one from a list of alternative propositions specified by the semantic content is true. S believes exactly one element of that list is true, assumes A knows which alternative is true, and puts pressure on A to provide this information. \\

checkQuestion &
A communicative function performed by S in order to know whether a proposition forming the semantic content is true. S holds the uncertain belief that it is true, assumes A knows whether it is true or not, and puts pressure on A to provide this information. \\

inform &
A communicative function performed by S in order to make the information contained in the semantic content known to A; S assumes that the information is correct. \\

answer &
A communicative function performed by S in order to make certain information available to A which S believes A wants to know; S assumes that this information is correct. \\

correction &
A communicative function performed by S in order to inform A that certain information which S has reason to believe A assumes to be correct is in fact incorrect, and that instead the information S provides is correct. \\

offer &
A communicative function by which S indicates their willingness and ability to perform the action specified by the semantic content, conditional on A's consent that S do so. \\

request &
A communicative function performed by S in order to create a commitment for A to perform a certain action in the manner or with the frequency described by the semantic content, conditional on A's consent. S assumes A is able to perform this action. \\

suggest &
A communicative function performed by S in order to make A consider the performance of a certain action specified by the semantic content. \\

accept &
A communicative function by which S commits themselves to perform an action that they have been requested or suggested to perform. \\

affirmation/encouragement &
A communicative function to affirm, comfort, reassure the person, or encourage them. \\

conditionalAccept &
A communicative function by which S indicates that they will consider the performance of an action depending on certain conditions that they make explicit. \\

agreement &
A communicative function performed by S in order to inform A that S assumes a given proposition to be true, which S believes A also assumes to be true. \\

confirm &
A communicative function performed by S in order to inform A that certain information that A wants to know, and concerning which A holds an uncertain belief, is indeed correct. \\

autoPositive &
A communicative function performed by S in order to inform A that S believes that S's processing of the previous utterance(s) was successful. \\

decline &
A communicative function by which S indicates that they refuse to perform an action that they have been requested or suggested to perform. \\

disagreement &
A communicative function performed by S in order to inform A that S assumes a given proposition to be false, which S believes A assumes to be true. \\

disconfirm &
A communicative function performed by S in order to let A know that certain information that A wants to know, and concerning which A holds an uncertain belief, is incorrect. \\

autoNegative &
A communicative function performed by S in order to inform A that S's processing of the previous utterance(s) encountered a problem. \\

stalling &
A communicative function performed by S in order to have a little extra time to construct their contribution or to suspend the dialogue for a short while. \\

retraction &
A communicative function performed by S in order to withdraw or abandon something that S just said within the same turn. \\

greeting &
A communicative function performed by S in order to inform A that S is present and aware of A's presence. \\

goodbye &
A communicative function performed by S in order to inform A that S intends the current utterance to be their final contribution to the dialogue. \\

thanking &
A communicative function performed by S in order to inform A that S is grateful for some action performed by A; S puts pressure on A to acknowledge this. \\

acceptThanking &
A communicative function performed by S in order to mitigate the feelings of gratitude which A has expressed. \\

apology &
A communicative function performed by S in order to signal that S wants A to know that S regrets something; S puts pressure on A to acknowledge this. \\

acceptApology &
A communicative function performed by S in order to mitigate the feelings of regret that A has expressed. \\
\end{longtable}

\begin{table}[t]
\centering
\begin{tabular}{
    >{\raggedright\arraybackslash}p{0.27\textwidth}
    >{\raggedright\arraybackslash}p{0.67\textwidth}
}
\toprule
\textbf{Communicative Function} & \textbf{DA Labels} \\
\midrule

\textbf{Information-seeking} &
setQuestion, choiceQuestion, propositionalQuestion, checkQuestion \\

\textbf{Information-providing} &
answer, inform, correction \\

\textbf{Commissive} &
offer \\

\textbf{Directive} &
suggest, request \\

\textbf{Feedback Positive} &
accept, conditionalAccept, agreement, confirm, autoPositive \\

\textbf{Feedback Negative} &
decline, disagreement, disconfirm, autoNegative \\

\textbf{Time and Communication} &
stalling, retraction \\

\textbf{Social Management} &
greeting, goodbye, thanking, acceptThanking, apology, acceptApology \\

\bottomrule
\end{tabular}
\caption{The Communicative Functions Adapted from \citep{duranInterannotatorAgreementUsing2022}}
\label{tab:cams_da_labels}
\end{table}

\subsection{Communication Breakdown and Repair Codebook}
\label{app:bcs_codebook}

\begin{longtable}{
    >{\raggedright\arraybackslash}p{0.20\linewidth}
    >{\raggedright\arraybackslash}p{0.44\linewidth}
    >{\raggedright\arraybackslash}p{0.30\linewidth}
}
\caption{Coding scheme for types of communication breakdown.}
\label{tab:breakdown_types} \\

\toprule
\textbf{Type of Breakdown} & \textbf{Definition} & \textbf{Example} \\
\midrule
\endhead

\bottomrule
\endfoot

Auditory issues &
Occurs when a child or robot utterance is not heard, registered, or is demonstrably misheard by the conversational partner. Evidence must indicate hearing or uptake difficulty, such as requesting repetition, correcting a mishearing, or repeating an utterance after it receives no acknowledgment. &
Robot: `` What do you think? Why did the little pig decide to go early to the fair?''
\newline
Child: ``Because the wolf doesn't eat him.''
\newline
...
\newline
Child: ``Because the wolf doesn't eat him.''
\newline
Robot: ``That's a smart idea. The little pig probably went early to stay safe and avoid meeting the wolf. It's good thinking to be careful.''
\\

\addlinespace

Complex utterance &
Occurs when a robot message is linguistically or conceptually complex and the child subsequently shows difficulty understanding or responding to it. Evidence includes requests for clarification or repetition (e.g., What do you mean?'') or expressions of formulation difficulty (e.g., I don't know how'' or I don't know what to say''). A prompt may be difficult even when short or grammatically simple. &
Robot: ``Let's imagine what we could do
at the fair with the little pig. First, maybe we'd ride
on a fun merry-go-round. What else do you think we could try next?''
\newline
Child: ``Say that question again.''
\\

\addlinespace

Turn-taking issues &
Occurs when the child is observably denied or loses the conversational floor. Evidence includes the robot beginning while the child's utterance is unfinished, overlapping timestamps showing that the robot cut the child off, the child explicitly saying they were not finished, or the child asking the robot to wait or allow more time. &
Child: ``Maybe playing tag-''
\newline
Robot: ``Maybe they played hide and seek or raced each other. What kind of adventures do you think they had running around?''
\newline
Child: ``I didn't finish my sentence.''
\newline
Robot: ``Whoops, my bad. Go ahead. I'm listening. What were you going to say?''
\\
\end{longtable}

\begin{longtable}{
    >{\raggedright\arraybackslash}p{0.20\textwidth}
    >{\raggedright\arraybackslash}p{0.44\textwidth}
    >{\raggedright\arraybackslash}p{0.30\textwidth}
}

\caption{Coding scheme for repair strategies following communication breakdowns.}
\label{tab:repair_types} \\

\toprule
\textbf{Type of Repair} & \textbf{Definition} & \textbf{Example} \\
\midrule
\endfirsthead

\toprule
\textbf{Type of Repair} & \textbf{Definition} & \textbf{Example} \\
\midrule
\endhead

\bottomrule
\endfoot

Repetition/Reattempt &
Is assigned when the strategy used to address a communication breakdown is to repeat the original message. Repetition can be exact or slightly modified for emphasis. &
Child: ``Chocolate.''
\newline
Robot: ``If a small mouse visited you,
what yummy snack would you share with him?'' (Failed to hear)
\newline
Child: ``Chocolate.''
\\

\addlinespace

Continuation &
Is assigned when the strategy for addressing a communication breakdown is to continue from where it was previously left off. &
Child: ``She s..''
\newline
Robot: ``Any ideas?''
\newline
Child: ``She said, `You're brave. You can do it. And if you, if you believe them, they would believe you.' ''
\\

\addlinespace

Correction &
Applies when a child corrects the AI or human partner to point out the mistake/error or request a correction. &
Robot: ``Oh, a Mona dance sounds awesome.
Why do you think that would make people happy?''
\newline
Child: ``I said Moana.''
\\

\addlinespace

Request for clarification &
Applies when a child/robot indicates confusion or a lack of understanding, such as saying ``I don't understand,'' ``I don't know what it meant,'' ``Huh?'', or ``What?''. &
Robot: ``Ooh, riding Ganesha's big mouse
sounds super fun. Where would you want to go
on that big adventure? Anywhere special?''
\newline
Child: ``What did you just say?''
\\

\addlinespace

Accommodation &
Demonstrates instances where the child adjusts their responses to match the AI's feedback.  &
Robot: ``Oops, my bad. You're right.
You said a dollhouse. That sounds super fun.
What would you do with the dollhouse if you were
that mouse?''
\newline
Child: ``I would definitely play with it.'' (The child never said dollhouse)
\\

\end{longtable}

\section{Pilot Study}
\label{app:pilot_study}
Although it is not a comparative study with particularly CA design, we reference the pilot study to understand children's interaction propensity in the observational study. Here, we share the details of the pilot study to establish for the validity and traceability of using its data. The pilot study is conducted in Summar 2025, before the official study in the fall semester. The study is located at the same school, with the students from a similar grades as our intended participants. 

The robotic system and interaction design is the same as the in the official study, with the only difference on the robot CA's conversational design, particularly, its turn-taking mechanics. In the pilot study, the robot used a conventional turn-taking design commonly used in HRI, in which the interlocutors' turn-taking follows a strict one-speaker-per-turn policy. The child can only take their turn after the robot's turn is finished and the robot's listening signal (a blue light ring). Children's speech during the robot's turn is not registered and does not interrupt the robot's turn. During the child's turn, we used a public automatic speech recognition (ASR) service to detect end-of-speech (EoS), upon which will mark the end of the child's turn. In the case when the child is silent, a 10-second silence is applied before it converts to the robot's turn. Similar to the official study, we used a separate LLM agent to continuously detect conversational ending signals (i.e., from speaker intent or conversation progress) to determine the end of a multi-turn dialog. Once a conversation ending is detected, the robot speaks its final ending statement (e.g., ``Let's go back to the story and see what happens next!''), and the app automatically closes the question prompt panel and returns to the storybook. The conversational backbones used in pilot study were from the same model family (i.e., GPT-4) around that time, and the same conversational strategy was used for the system prompts for the robot CA's utterances. The robot's voice and non-verbal design is also kept same as the official study. In other words, children in the pilot study interacted with a robot CA with strict turn-taking behaviors where they need to abide by one-speaker policy.

The pilot study was conducted over a month, with $12$ participants enrolled. Participants' demographics information are summarized here: age $6.04 \pm 0.54$; gender (F/M) $2:10$. Each participants finished $3$ sessions, excluding the introduction session, and their study descriptive data is summarized in Table~\ref{tab:chri-di_descriptives}.

{\sffamily
    \begin{table*}[ht!]
        \rmfamily
        \centering
        \begin{tabular}{c|c|c}
            {\textbf{}}  & 
            {\textbf{Pilot Study}}  &
            {\textbf{Observation Study}} \\
            \Xhline{2\arrayrulewidth}
            & \multicolumn{2}{c}{\textit{Session-Level}} \\ 
            \cline{2-3}
            Page/Session & $17.03\pm6.10$ & $18.19\pm5.16$ \\
            Dialog/Session & $5.25\pm3.76$ & $4.67\pm2.74$ \\
            Dialog Length (s) & $33.72 \pm 30.88$ & $48.76 \pm 34.50$\\
            Dialog Count & $177$ &  $185$ \\
            \Xhline{2\arrayrulewidth}
            & \multicolumn{2}{c}{\textit{Turn-Level}} \\ 
            \cline{2-3}
            Total Turns-Child & $393$ & $751$ \\
            Total Turns-Robot & $555$ & $800$ \\
            Total Turns & $948$ & $1551$  \\
            \cline{2-3}
            Child TPD & $2.22\pm1.$ & $4.06\pm2.33$ \\
            Robot TPD & $3.14\pm1.57$ & $4.32\pm2.88$ \\
            Child Turn Share & $0.407 \pm 0.127$ & $0.516 \pm 0.139 $\\
            \Xhline{2\arrayrulewidth}
            & \multicolumn{2}{c}{\textit{Word-Level}} \\ 
            \cline{2-3}
            Child WPT & $6.59 \pm 5.78$ & $6.17\pm6.59$ \\
            Robot WPT & $22.39 \pm 12.31$ & $17.05 \pm 11.19$ \\
            \Xhline{2\arrayrulewidth}
        \end{tabular}
        \captionsetup{width=0.5\linewidth}
        \caption{Descriptive statistics of children's turn-taking behaviors in the pilot study and the official observation study. }
        \label{tab:chri-di_descriptives}
    \end{table*}
}

\end{document}